\documentclass[%
reprint,
superscriptaddress,
showpacs,preprintnumbers,
nofootinbib,
 amsmath,amssymb,
floatfix,
]{revtex4-1}
\usepackage[colorlinks=true,
urlcolor=darkraspberry,
linkcolor=darkraspberry,
citecolor=darkraspberry,
linktocpage=true,
pdfproducer=medialab,
pdfa=true,
anchorcolor=blue]{hyperref}%
\usepackage{xcolor}
\definecolor{cambridgeblue}{rgb}{0.64, 0.76, 0.68}
\definecolor{darkraspberry}{rgb}{0.53, 0.15, 0.34}
\usepackage{graphicx}
\usepackage{dcolumn}
\usepackage{bm}
\usepackage{amssymb}
\usepackage{placeins}
\usepackage{comment}
\usepackage{subcaption}

\usepackage{tikz}
\usepackage[compat=1.0.0]{tikz-feynman}
\usepackage{etoolbox}
\usepackage{orcidlink}
\usepackage{float}
\usepackage[utf8]{inputenc} 
\usepackage{xcolor}
\usepackage{hyperref}
\usepackage{fancyhdr}
\usepackage[normalem]{ulem}  

\begin{document}

\title{Long-lived dark photons and axion-like particles from low reheating freeze-in at the FCC-ee}

	\author{Paulo Areyuna C.\,\orcidlink{0000-0003-0061-4961}}
	\email{ pareyunac@estudiante.uc.cl}
	\author{Giovanna Cottin\,\orcidlink{0000-0002-5308-5808}}
	\email{gfcottin@uc.cl}
	\author{Jorge Lucero\,}
	\email{jorge.lucero@uc.cl}

	\affiliation{Instituto de F\'isica, Pontificia Universidad Cat\'olica de Chile, Avenida Vicu\~{n}a Mackenna 4860, Santiago, Chile}
\affiliation{Millennium Institute for Subatomic Physics at the High Energy Frontier (SAPHIR), \\ Fern\'andez Concha 700, Santiago, Chile}

\date{\today}

\begin{abstract}
We study the dark matter and collider phenomenology of a 
dark sector featuring a dark vector boson and an axion-like 
particle (ALP), interacting with the Standard Model through 
the dark-axion and Higgs portals, at the Future Circular Collider in electron-positron mode (FCC-ee). Depending on which portal is enabled and the mass hierarchies of the particles in the dark sector, visible displaced decays of a long-lived mediator (either the dark photon or the ALP) could be identified by the IDEA proposed detector at FCC-ee. Considering freeze-in production of the dark matter candidate in each portal, we determine which values of the reheating temperature are both consistent with the relic abundance and lie in a region of parameter space that searches for displaced vertices can probe. This work joins other efforts in motivating the exploration of low, $\mathcal{O}$(GeV), reheating scenarios with displaced searches at future colliders.

\end{abstract}

\maketitle

\tableofcontents



\section{\label{sec:level1} Introduction}

The nature of Dark Matter (DM) remains one of the main open questions in particle physics and cosmology. Among the different mechanisms proposed to explain the observed DM abundance, the freeze-in paradigm~\cite{Hall:2009bx,Bernal:2017kxu} provides a particularly interesting connection between particle physics and the thermal history of the early Universe. In freeze-in scenarios, DM is produced through feeble interactions with the Standard Model (SM), never reaching thermal equilibrium with the primordial plasma. Depending on the production mechanism, the resulting relic abundance can retain information about the temperatures reached by the Universe after inflation, providing a possible connection between DM phenomenology and the reheating temperature, $T_{\rm RH}$, which remains largely unconstrained \cite{Sarkar:1995dd,Kawasaki:2000en,Hannestad:2004px,DeBernardis:2008zz,deSalas:2015glj,Silva-Malpartida:2023yks}.

Within this framework, the dark-axion portal~\cite{Kaneta:2016wvf} provides a simple scenario for exploring the interplay between DM, cosmology, and collider phenomenology. The model contains an axion-like particle (ALP) and a dark photon, with interactions connecting the dark sector to the SM through higher-dimensional operators. Depending on the parameter space, either the ALP or the dark photon can account for the observed DM relic abundance. Several works have explored the phenomenology of the dark-axion portal in different parameter and cosmological regimes \cite{DiazSaez:2024dzx,Arias:2025tvd,Arias:2025nub,C:2026bqd,Kaneta:2016wvf,Kaneta:2017wfh,Hook:2021ous,Jodlowski:2024ayf}. In the freeze-in regime, the small couplings required to reproduce the observed DM abundance can lead to long-lived particles (LLP)~\cite{Alimena:2019zri}, provided that the relevant decay channels are sufficiently suppressed. This opens the possibility of probing the dark sector through displaced signatures at particle colliders (see refs.~\cite{Co:2015pka,Belanger:2018sti,Calibbi:2018fqf,Junius:2019dci,Calibbi:2021fld,Allahverdi:2021grt,Becker:2023tvd,Bishara:2024rtp} for earlier works on freeze-in production and the reheating history with displaced collider probes), while simultaneously exploring its connection to the thermal history of the early Universe.

An interesting extension of this scenario consists of introducing a Higgs-portal interaction involving the ALP mediator. This additional interaction provides a new production mechanism for the ALP, both in the early Universe and at particle colliders. In particular, it allows the production of the mediator to be less dependent on the strength of the dark-axion portal, potentially extending the collider sensitivity towards larger values of the effective suppression scale, $\Lambda$. From a cosmological perspective, however, the Higgs-portal can significantly modify the production history of the dark sector, and may even bring the ALP into thermal equilibrium with the SM plasma~\cite{DiazSaez:2024dzx}. Consequently, the relic abundance can no longer be described by the pure freeze-in approximation across the entire parameter space. Understanding the interplay between these interactions is therefore critical for identifying regions that are both cosmologically viable and experimentally accessible.

The small masses and suppressed couplings characteristic of these scenarios make future high-luminosity lepton colliders particularly attractive. In this work, we focus on the Future Circular Collider in  electron-positron mode (FCC-ee)~\cite{Benedikt:2651299,Agapov:2022bhm}\footnote{For a recent study of the dark-axion with a Higgs-portal model at the LHC and FCC-hh, see Ref.~\cite{C:2026bqd}.}, whose clean collision environment and high luminosity provide an excellent setting to search for weakly coupled and potentially long-lived states. Previous work in Ref.~\cite{Jodlowski:2024ayf}  investigated the sensitivity of the first stage of the FCC-ee to the dark-axion portal. Here, we extend this analysis to the different stages of the FCC-ee program, systematically studying how the collider sensitivity evolves across the available center-of-mass energies, integrated luminosities and with updated geometrical acceptance of the proposed IDEA detector at FCC-ee~\cite{IDEAStudyGroup:2025gbt} to estimate sensitivities to displaced mediator decays. We also investigate how introducing the Higgs-portal modifies the accessible parameter space, consistent with the DM relic abundance, particularly in regions where the dark-axion portal alone would lead to suppressed production rates.

Our goal is to determine the regions of the dark-axion portal parameter space that can be probed at the FCC-ee, considering both the pure dark-axion portal scenario and its extension with the Higgs-portal. To this end, we study the dark matter relic abundance under different assumptions about the reheating temperature, accounting for the possibility of ALP thermalization when the Higgs-portal is included. We then investigate the corresponding collider phenomenology, focusing on the production and decay of long-lived states. Since the relic abundance can depend strongly on $T_{\rm RH}$, combining cosmological requirements with collider sensitivities provides a way to explore the connection between particle physics and the thermal history of the early Universe. In this context, we investigate the potential of the FCC-ee to probe cosmologically motivated regions of the parameter space and assess under which conditions collider observations with displaced signatures could provide indirect information about the reheating temperature.

The paper is structured as follows. In section~\ref{sec:model} we introduce the model under consideration together with the relevant  parameters. In section~\ref{sec:DM} the dark matter phenomenology of the model is addressed, considering both the pure dark-axion and its Higgs-portal extension. In both cases, the impact of both mass hierarchies we consider are detailed, yielding either a vector DM (with the ALP as the long-lived mediator) or ALP DM candidate (with the vector as the long-lived mediator). In section~\ref{sec:LLP} we study the long-lived collider phenomenology and propose dedicated searches at FCC-ee with displaced decays, by estimating the probability of decay at the IDEA detector by parameterizing its geometrical acceptance. Sensitivity estimates with at least one (for the pure dark-axion portal signature) or two displaced vertices (for the Higgs-portal) are provided. We summarize our findings in section~\ref{sec:summary}. Appendix~\ref{sec.appendix} shows  analytical details on the cross-section to produce the dark mediator in the pure dark-axion scenario.

\section{The Model}
\label{sec:model}

We introduce a massive vector boson $V_\mu$ from a $U(1)_V$ gauge symmetry extension, and a pseudoscalar ALP $\phi$. We also include a discrete $Z_2$ symmetry on which the dark fields transform in an odd way, while all the SM fields are even. The discrete symmetry forbids kinetic mixing and any interaction with an odd number of dark particles. The only interactions that does not break the $Z_2$ are the Higgs-portal with the ALP and the axion-portal, which couples the dark fields to the hypercharge boson field strength $B_{\mu\nu}$. The extension of the SM is given by~\cite{DiazSaez:2024dzx}:
\begin{equation}
\begin{gathered}
    \mathcal{L}\supset-\frac{1}{4}V_{\mu\nu}V^{\mu\nu}+\frac{1}{2}m_V^2V_\mu V^\mu+\frac{1}{2}\partial_\mu\phi\partial^\mu \phi-\frac{1}{2}m_\phi^2\phi^2\\-
    \lambda_\phi\phi^4-\lambda_{HS}\phi^2|H|^2+ \frac{c_5}{\Lambda}\phi V_{\mu\nu}\tilde{B}^{\mu\nu},
\end{gathered}
\end{equation}
where $H$ is the SM Higgs doublet and $B_{\mu\nu}=\partial_\mu B_\nu-\partial_\nu B_\mu$. The couplings $\lambda_\phi$ and $\lambda_{HS}$ denote the ALP quartic self-interaction and its interaction with the Higgs field, respectively. The first one does not affect the relic density, while the latter could allow the ALP to thermalize.
The parameters $m_V$ and $m_\phi$ are the masses of the vector boson and the ALP, respectively. The cut-off scale $\Lambda$ corresponds to suppression of the non-renormalizable operator, and $c_5$ is a dimensionless Wilson coefficient, which will be set to 1 for definiteness. Additionally, $\tilde{B}^{\mu\nu}$ denotes the dual field strength tensor given by:
\begin{equation}
    \tilde{B}^{\mu\nu}=\frac{1}{2}\epsilon^{\mu\nu\alpha\beta}B_{\alpha\beta},
\end{equation}
where $\epsilon^{\mu\nu\alpha\beta}$ is total antisymmetric 4-dimensional Levi-Civita pseudotensor.

Following the recent usage of ALP literature \cite{Arenaza:2026pxp, Merlo:2026urx}, we refer to $\phi$ as an ALP: a CP-odd pseudoscalar with dimension-5 topological coupling to gauge strengths, whose mass and coupling are independent parameters, unlike the QCD axion. The classical shift symmetry is softly broken in the quartic term, the mass term, and the Higgs-portal. We keep them since they are the leading couplings allowed by the $Z_2$ symmetry. They do not affect the $\phi V_{\mu\nu}\tilde{B}^{\mu\nu}$ axion-like operator and the parameter independence.

After electroweak symmetry breaking the hypercharge boson will acquire a contribution from the photon and the $Z$ boson. This is given by:
\begin{equation}
    B_\mu =c_WA_\mu-s_WZ_\mu,
\end{equation}
where $c_W=\cos\theta_W$ and $s_W=\sin\theta_W$, and $A_\mu$ and $Z_\mu$ denotes the photon and the $Z$ boson field, respectively.

In this work, we study both hierarchies $m_\phi>m_V$ and $m_\phi<m_V$. Due to the non-renormalizable interactions, the heaviest particle would decay, being the long-lived dark sector mediator, while the lightest remain stable, the DM candidate. Our model has 4 free parameters $\{m_\phi,m_V,\Lambda,\lambda_{HS}\}$. Table \ref{table_parameters} summarizes the scanned range of values of the model parameters. In what follows, the DM mass will be either fixed or vary between 0.05 GeV and 10 GeV.

\begin{table}[h!]
    \centering
    \begin{tabular}{|c|c|}
    \hline 
        Parameter & Range [GeV] \\ \hline
        $m_{DM}$ & $\text{min}(m_V,m_\phi)$  \\ \hline
        $m_{\text{med}}$ & $[m_{\text{DM}}, 10^2]$  \\ \hline
        $\Lambda$ & $[10^3, 10^{13}]$ \\ \hline
        $\lambda_{HS}$ & $[10^{-6}, 10^{-2}]$ \\
    \hline
    \end{tabular}
    \caption{Table of parameter ranges. The $m_{\text{DM}}$ is the mass of the dark matter, $m_{\text{med}}$ is the mass of the dark sector mediator, and $\lambda_{HS}$ the Higgs-portal coupling.}
    \label{table_parameters}
\end{table}

Regardless of the dark sector mediator, it would have two different decay modes: 2-body and 3-body decays. The 2-body decay has a photon and DM as final state\footnote{Due to the $m_{\text{med}}$ range considered, the $Z$ boson can not be on-shell. The photon is the only on-shell gauge boson in the final state.}, this is, $\text{mediator}\to\gamma+\text{DM}$. The 3-body decay has a pair of DM and a pair of fermions, which comes from a virtual photon or $Z$ boson, this is, $\text{mediator}\to \text{DM}+\gamma^*/Z^*\to 2\text{DM}+f^-f^+$. A massless-DM approximation of the 3-body decay width formulae is given in \cite{Jodlowski:2024ayf}\footnote{This analytical expression together with the cross-section calculated in Appendix~\ref{sec.appendix} are used for the analytical theory estimates in gray on Figure~\ref{fig:displaced_axion_portal}.}. While the 2-body decay width expressions are given by:

\begin{equation}
    \Gamma(\phi\to\gamma V) = \frac{c_W^2}{8\pi\Lambda^2}m_\phi^3\left(1-\frac{m_V^2}{m_\phi^2}\right)^3
\end{equation}
\begin{equation}
    \Gamma(V\to\gamma\phi) = \frac{c_W^2}{24\pi\Lambda^2}m_V^3\left(1-\frac{m_\phi^2}{m_V^2}\right)^3.
    \label{eq:Vgammaphi}
\end{equation}

\begin{figure}
    \centering
    \includegraphics[width=\linewidth]{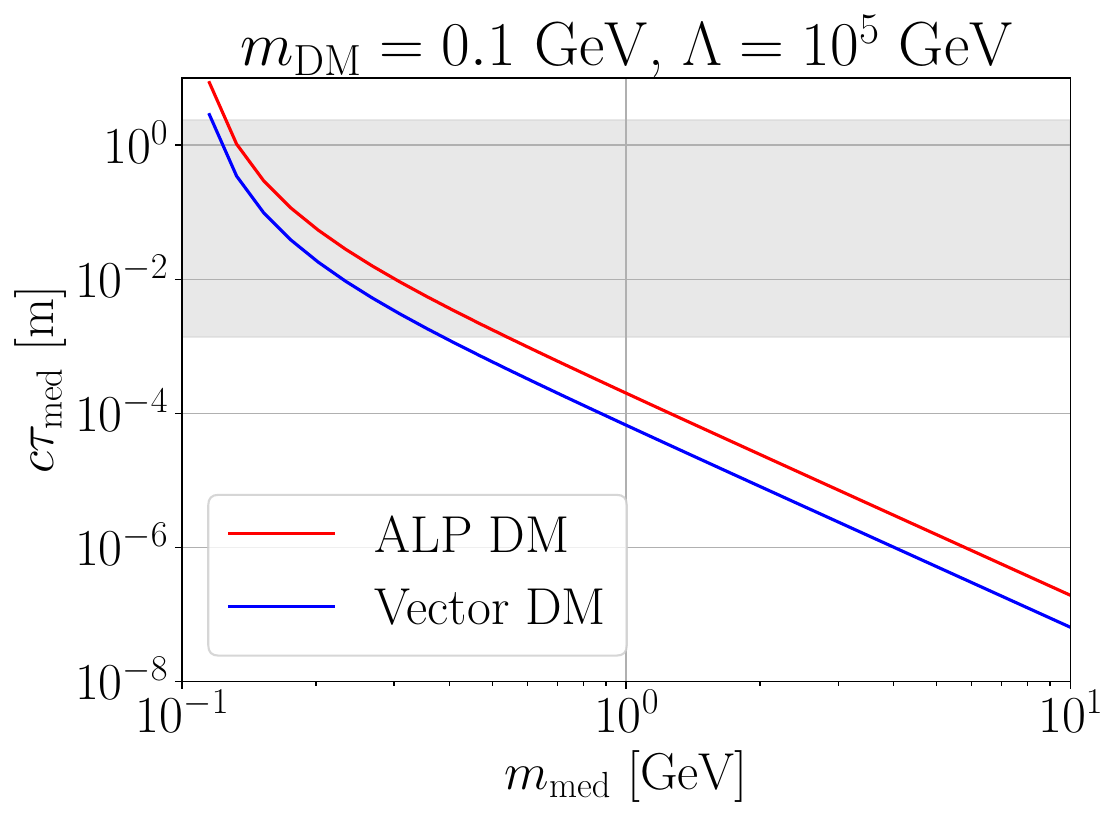}
    \caption{Mediator lifetime as a function of the mediator mass, for both DM scenarios. The grey band highlights the dimensions of the IDEA detector at FCC-ee.}
    \label{fig:ctau_comparison}
\end{figure}

\begin{figure}
    \centering
    \includegraphics[width=\linewidth]{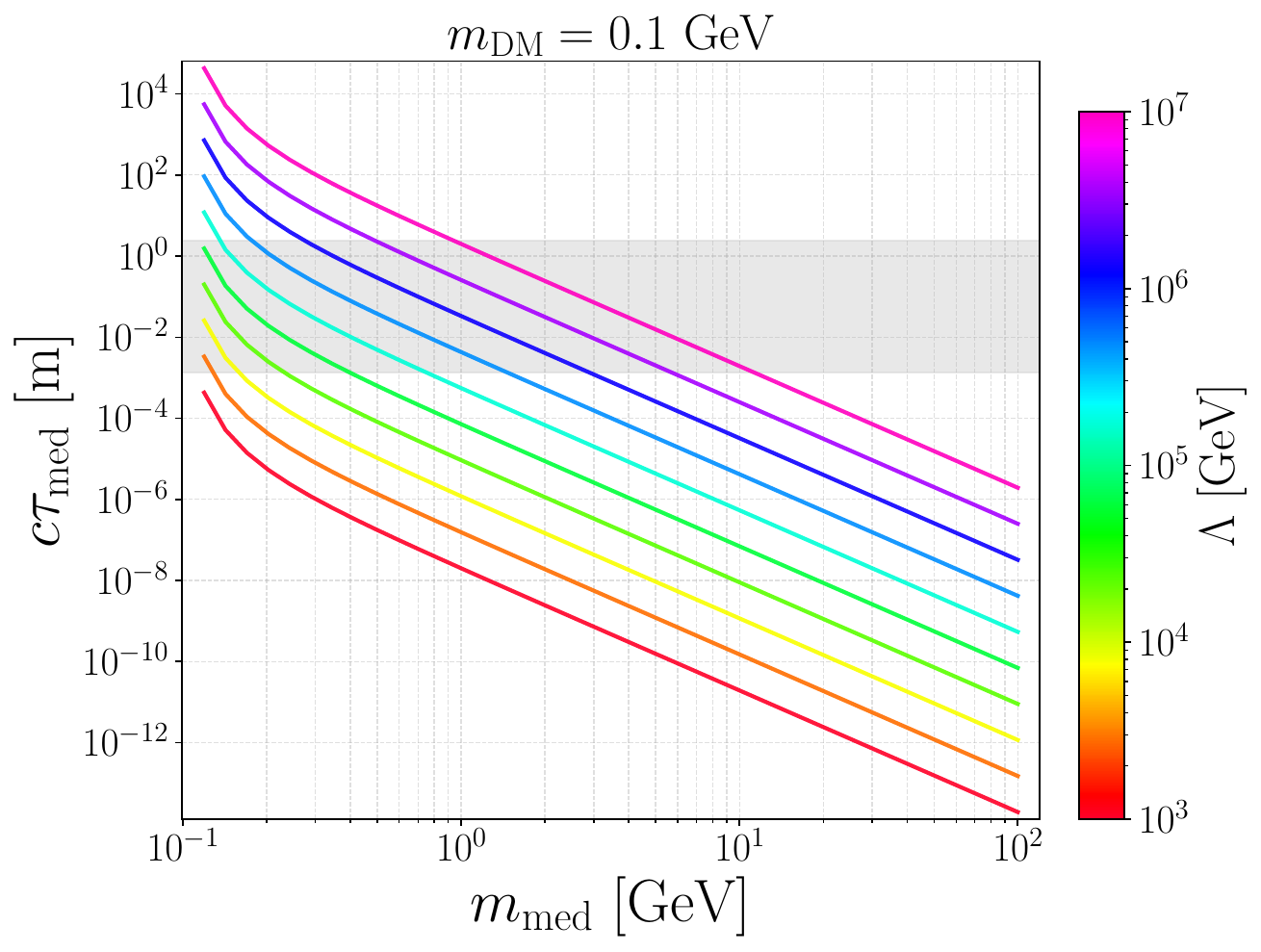}
        \includegraphics[width=\linewidth]{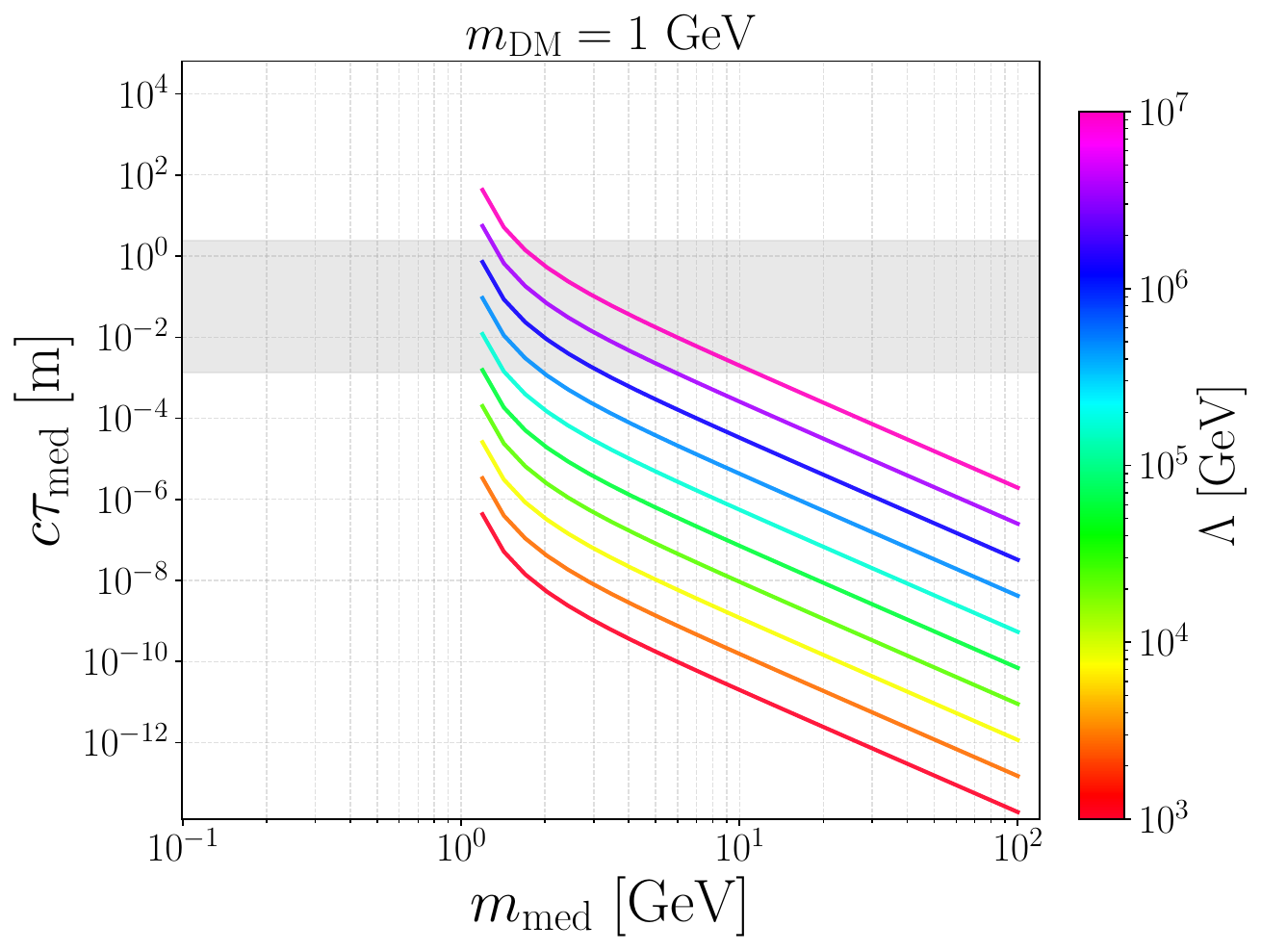}
    \caption{Mediator lifetime dependence on the model parameters, for the ALP DM scenario for two fixed choices of the DM mass of 0.1 GeV (top) and 1 GeV (bottom). The grey band highlights the dimensions of the IDEA detector at FCC-ee.}
    \label{fig:liftime_alp}
\end{figure}

The difference in the mediator lifetime between the two DM scenarios is illustrated in Figure \ref{fig:ctau_comparison}. Although both scenarios exhibit a similar dependence on the model parameters, their predicted lifetimes differ by approximately a factor of three. The dependence of the mediator lifetime on the model parameters is further explored in Figure \ref{fig:liftime_alp} for the ALP DM scenario, for two fixed choices of the DM mass of 0.1 GeV and 1 GeV. As shown in this figure, displaced decays potentially accessible to IDEA-like detectors at the FCC-ee are expected for mediator masses up to approximately $10$ GeV. For heavier mediators, achieving sufficiently long lifetimes requires increasing the cutoff scale $\Lambda$. However, this also suppresses the mediator production cross section, significantly reducing the prospects for observing such signatures at the FCC-ee.

The Higgs boson would decay to pair of $\phi$ if $2m_\phi<m_h$. The decay width of this interactions is given by \cite{Arias:2025tvd},
\begin{equation}
    \Gamma(h\to\phi\phi)=\frac{\lambda_{HS}^2v^2}{8\pi m_h}\sqrt{1-\frac{4m^2_\phi}{m_h^2}},
\end{equation}
where $v=246$ GeV is the Higgs field vacuum expectation value.

\section{Dark Matter phenomenology}
\label{sec:DM}

The strongest constraint on any DM model is the relic density measured by PLANCK \cite{Planck:2018vyg}, with a reported value of
\begin{equation}
    \Omega h^2=0.120\pm 0.001
\end{equation}

Due to the feeble interactions between the dark sector and the SM, the observed dark matter relic abundance can be generated through the freeze-in mechanism. This production mechanism was studied in Ref.~\cite{Arias:2025nub} for the ALP dark matter scenario. In this section, we revisit the relic abundance calculation, focusing on the parameter space relevant for searches at the FCC-ee. Our numerical analysis is performed using \verb|micrOMEGAs| version 6.2.3 \cite{Belanger:2018ccd} under the instantaneous reheating approximation.

We consider two distinct scenarios. First, we investigate the pure dark-axion portal limit ($\lambda_{HS}=0$), considering both possibilities for the dark matter candidate: vector DM and ALP DM. Second, we introduce a nonzero Higgs-portal coupling and study its impact on the relic abundance. In the ALP DM case, the contribution from the dark-axion portal is subdominant, and the resulting relic abundance is therefore well approximated by that of the Higgs-portal scalar singlet model \cite{Silva-Malpartida:2023yks}. Consequently, we restrict our analysis of this second scenario to vector DM.

\subsection{Pure dark-axion portal}
In this scenario, the production processes are equivalent for both mass hierarchies, with the main differences arising from the Lorentz structures associated with the spin of the DM candidate. The relic abundance is computed using the freeze-in routines implemented in \verb|micrOMEGAs|, assuming that both the DM candidate and the mediator remain out of thermal equilibrium with the SM plasma throughout their cosmological evolution. Consequently, their production is treated in the feeble-coupling regime, where their backreaction on the thermal bath can be neglected. In this work, we focus on the low-reheating-temperature regime, where $T_{\mathrm{RH}}$ can be comparable to or smaller than the masses of the particles involved in DM production. In this regime, the relic abundance becomes particularly sensitive to $T_{\mathrm{RH}}$, as the production rates can be significantly affected by Boltzmann suppression.

\begin{figure}
    \centering
    \includegraphics[width=\linewidth]{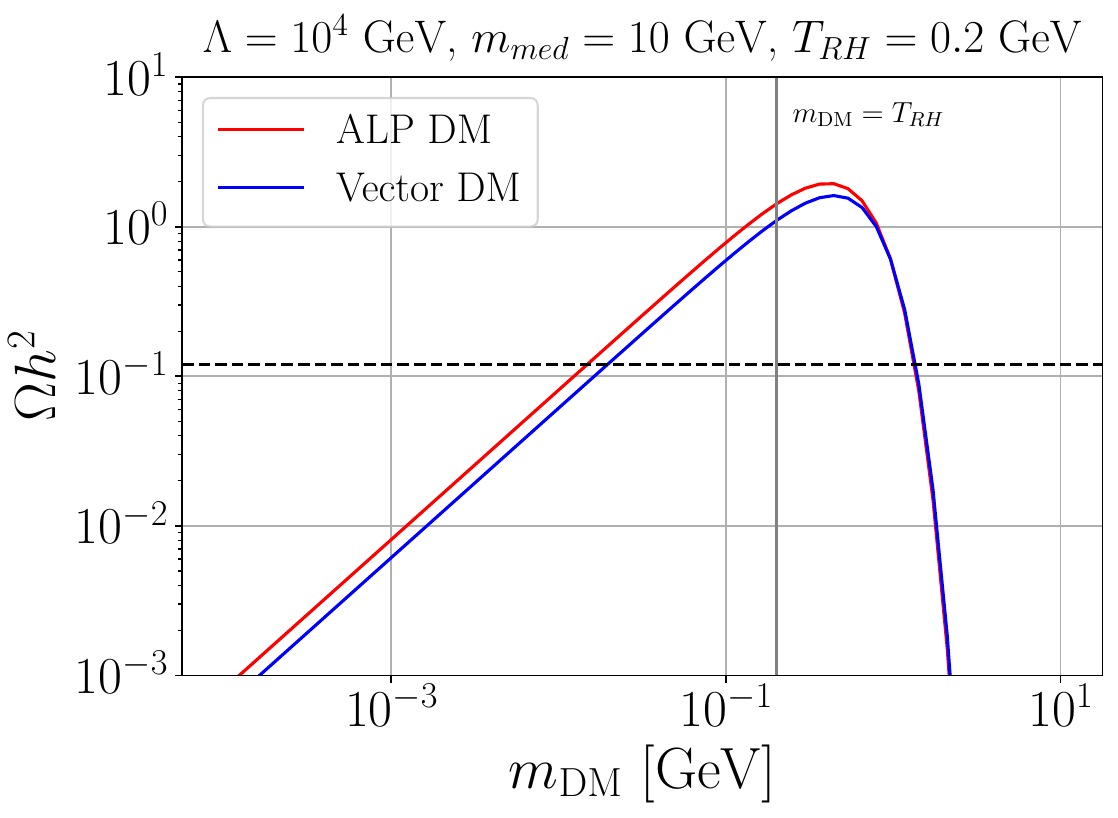}
    \caption{Dark matter relic density as a function of the DM mass, for a representative choice of the model parameters considering both vector and ALP DM scenarios. The dashed black line highlights the PLANCK measurement.}
    \label{fig:relic_mdm}
\end{figure}

As shown in Figure \ref{fig:relic_mdm}, the relic abundance exhibits a strong dependence on the DM mass, as expected in freeze-in scenarios. An important feature of this dependence is the transition between two production regimes. For $m_{\mathrm{DM}} \gtrsim T_{\mathrm{RH}}$, Boltzmann suppression becomes increasingly important, modifying the scaling of the relic abundance with the DM mass. This can lead to a non-monotonic dependence on $m_{\mathrm{DM}}$, giving rise to a degeneracy in which the observed relic abundance can be reproduced for different DM masses while keeping the remaining model parameters fixed.

\begin{figure}
    \centering
    \includegraphics[width=\linewidth]{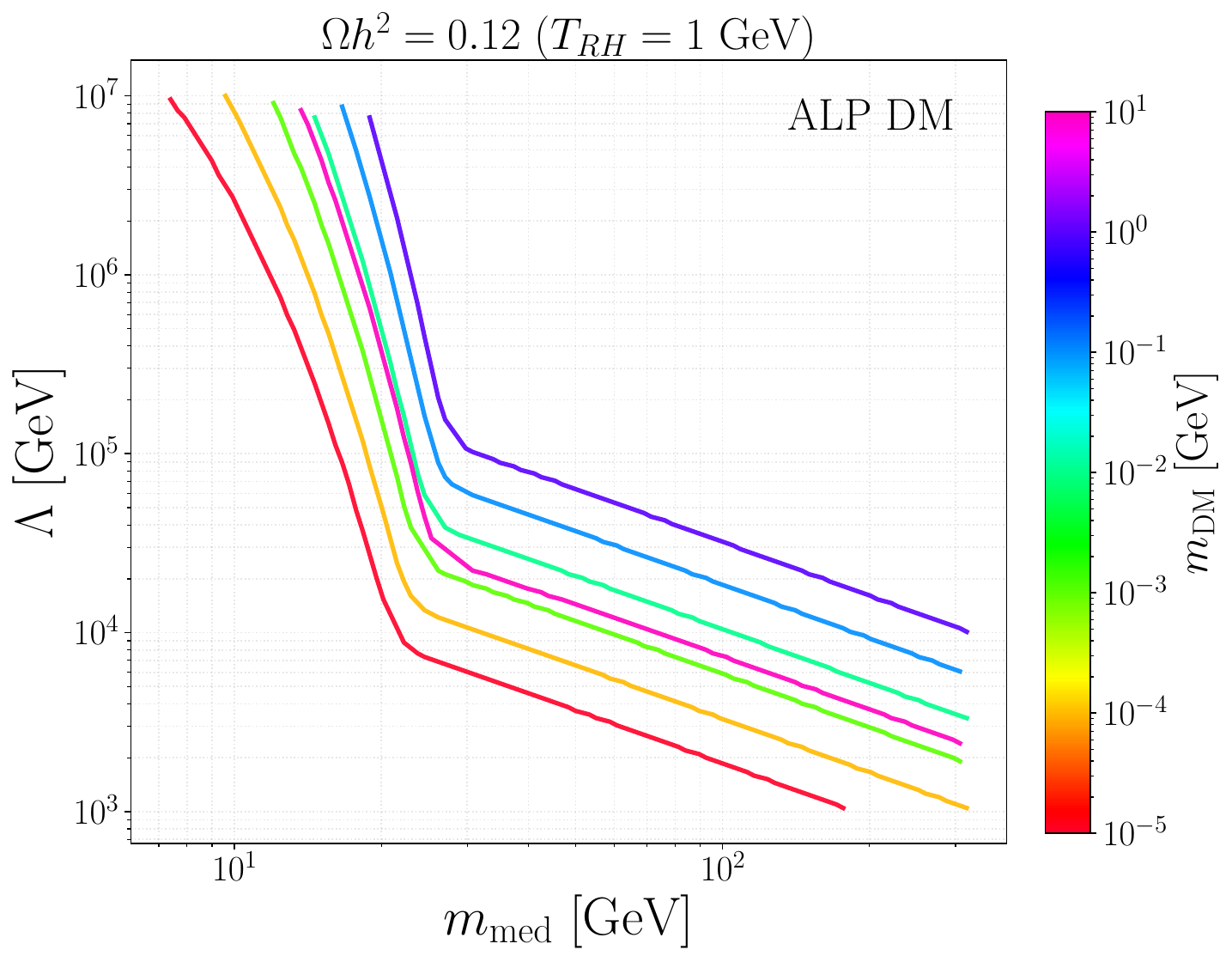}
    \caption{Parameter space points satisfiying the relic density measurement, as a function of the model parameters for a representative value of the reheating temperature.}
    \label{fig:relic_2}
\end{figure}

To further investigate the implications of this mass dependence, Figure \ref{fig:relic_2} presents the parameter space compatible with the observed DM relic abundance for different DM masses and a fixed reheating temperature of 1 GeV. 
A distinctive feature of these curves is the presence of a 
kink, separating two regions with markedly different slopes. 
This feature arises from a transition between the dominant 
DM production channels. For smaller mediator masses, the 
production is dominated by processes such as 
$u\bar{u}\to V\phi$, which involve the production of an 
on-shell mediator and are therefore strongly suppressed as 
$m_{\mathrm{med}}$ increases. For larger mediator masses, 
processes such as $\gamma\gamma\to\phi\phi$, mediated by 
a virtual vector boson, become dominant. The weaker dependence 
of these processes on the mediator mass accounts for the 
flatter behavior of the curves beyond the kink.

Interestingly, the viable solutions form a relatively narrow band in the $(m_{\mathrm{med}},\Lambda)$ plane, despite spanning several orders of magnitude in $m_{\mathrm{DM}}$. This suggests that, within the parameter space considered, varying the DM mass does not drastically alter the overall structure of the cosmologically viable region. This observation motivates fixing the DM mass to representative benchmark values in the subsequent collider analysis, while acknowledging that its precise value may still affect the mediator decay widths and collider kinematics, particularly near kinematic thresholds.

\subsection{Opening up the Higgs-portal}

So far, we have considered the pure dark-axion portal scenario, where the production of DM is controlled by the effective coupling $\Lambda^{-1}$. However, introducing the Higgs- portal opens up additional possibilities, both from a cosmological and a collider perspective. In particular, the Higgs-portal provides an additional production mechanism for the ALP at colliders, potentially leading to observable signatures even for larger values of $\Lambda$, where the dark-axion portal is strongly suppressed. This motivates exploring regions of the parameter space that would otherwise be difficult to probe through the dark-axion portal alone.

From a cosmological perspective, the Higgs-portal interaction can potentially bring the ALP into thermal equilibrium with the SM plasma, challenging the validity of the pure freeze-in approximation, in which both dark-sector species are assumed to remain thermally decoupled. To account for this possibility, we compute the DM relic abundance using the \texttt{darkOmegaNTR} routine implemented in \texttt{micrOMEGAs}, which allows us to follow the coupled Boltzmann evolution of the ALP and DM abundances without imposing the pure freeze-in approximation. We assume vanishing initial abundances for both species at the reheating temperature, $T_{\mathrm{RH}}$.

\begin{figure}
    \centering
        \includegraphics[width=\linewidth]{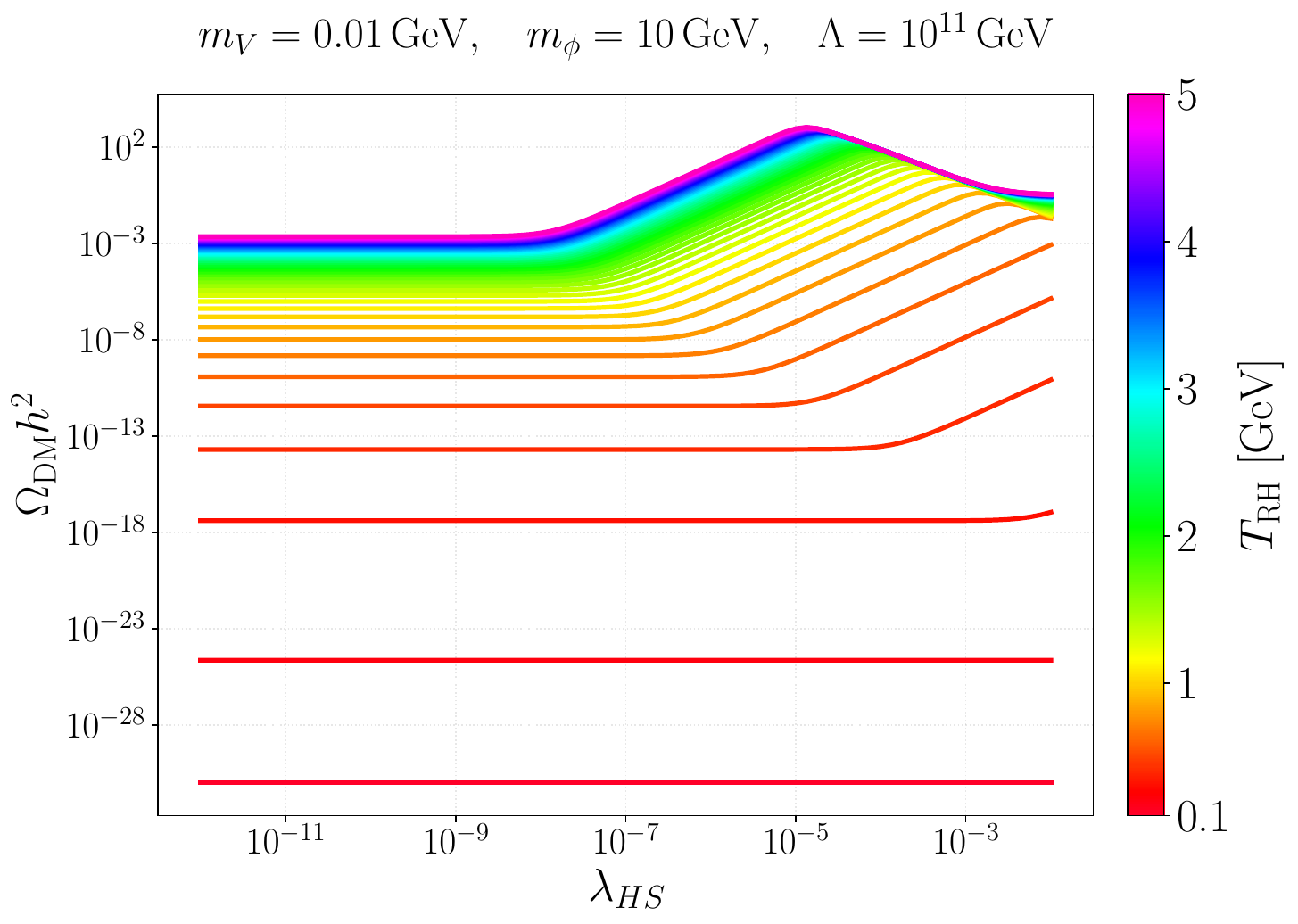}
    \includegraphics[width=\linewidth]{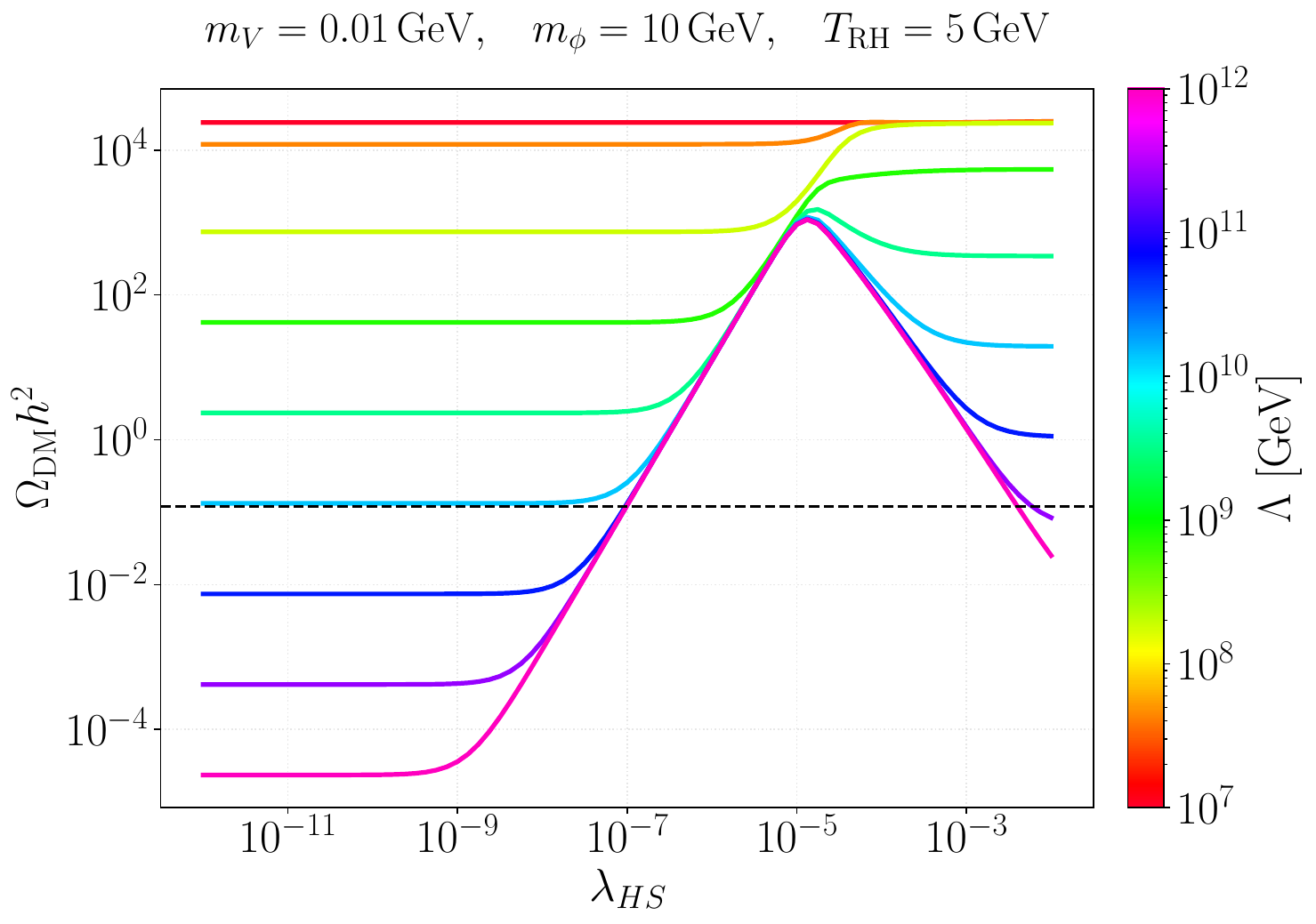}
    \caption{Relic density dependence on $\lambda_{HS}$, for different choices of $T_{\text{RH}}$ (top) and $\Lambda$ (bottom).}
    \label{fig:omega_vs_lambdahs}
\end{figure}

\begin{figure}
    \centering
    \includegraphics[width=\linewidth]{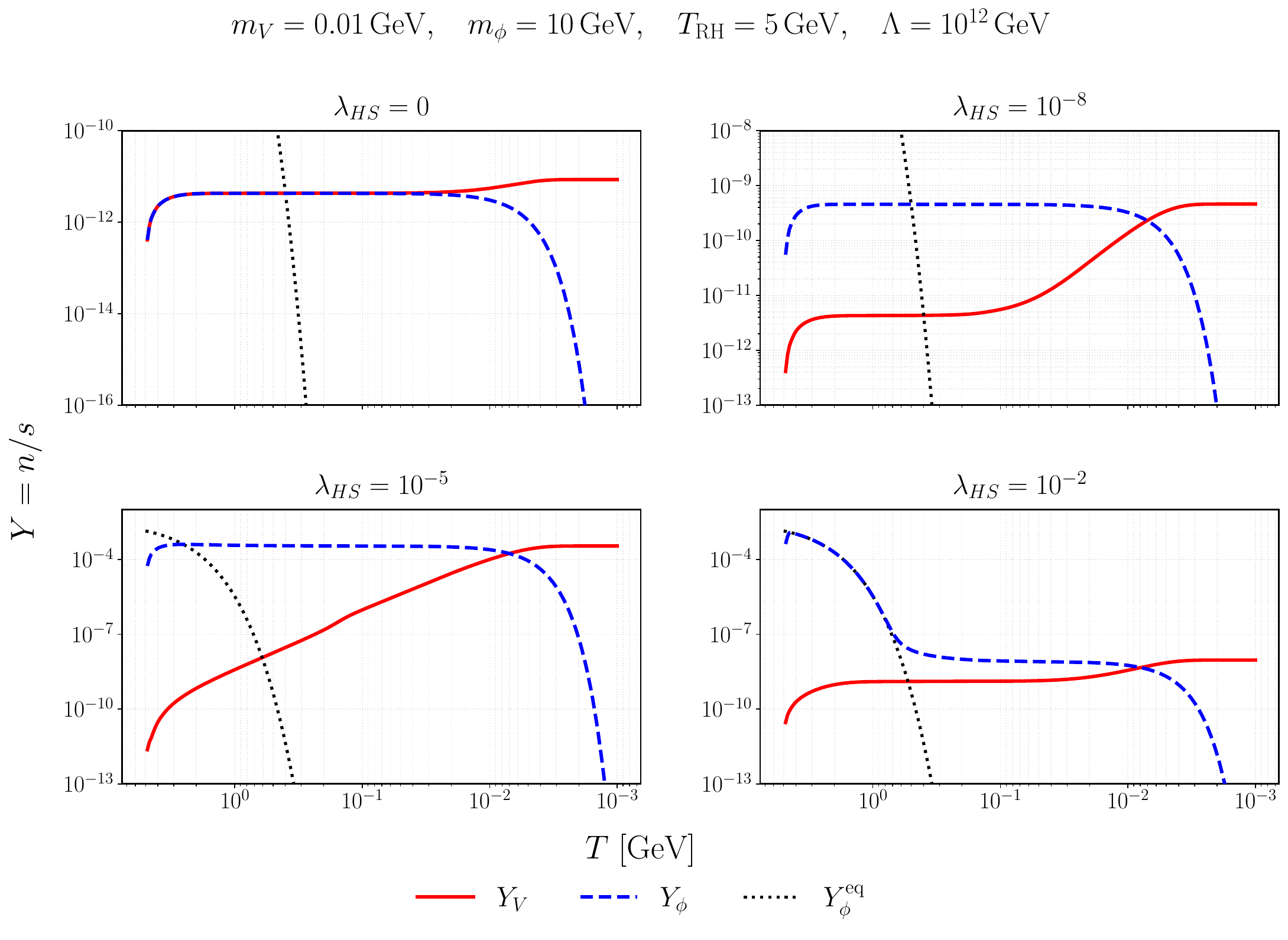}
    \caption{Evolution of the ALP (blue dashed) and vector dark matter (red solid) yields, defined as $Y_i=n_i/s$, where $n_i$ is the number density of species $i$ and $s$ is the entropy density of the Universe. The black dotted curves represent the equilibrium ALP yield. Vanishing initial abundances are assumed for both dark-sector species at $T_{\mathrm{RH}}$. Each panel corresponds to a fixed choice of the Higgs-portal coupling.}
    \label{fig:abundances_yield}
\end{figure}

As shown in Figure \ref{fig:omega_vs_lambdahs}, the impact of $\lambda_{HS}$ on the relic density strongly depends on the values of $\Lambda$ and $T_{\mathrm{RH}}$. In particular, the Higgs-portal becomes increasingly relevant for higher reheating temperatures, while its effects are more pronounced when the dark-axion portal is sufficiently suppressed. Interestingly, for large values of $\Lambda$, the relic density exhibits a non-monotonic dependence on $\lambda_{HS}$, reaching a maximum around $\lambda_{HS}\sim 10^{-5}$ 
before decreasing at larger couplings. This behavior 
reflects the transition between different production 
regimes, as confirmed by the evolution of the ALP 
abundance towards its equilibrium value for sufficiently 
large Higgs-portal couplings (see Figure \ref{fig:abundances_yield}). Similar transitions between production regimes  have been discussed in Ref. \cite{Lopez-Honorez:2022sge}.

To further investigate this behavior, we show in Figure \ref{fig:abundances_yield} the evolution of the ALP and dark matter abundances for four representative values of $\lambda_{HS}$, assuming vanishing initial abundances at $T_{\mathrm{RH}}=5$ GeV . 
The choice of this reheating 
temperature is motivated by the complementarity with our 
previous study at hadron colliders \cite{C:2026bqd}, which 
explored reheating temperatures starting at 10 GeV. 
Here, we extend our analysis to lower reheating temperatures.

For $\lambda_{HS}=0$, both particles are produced through the dark-axion portal, resulting in very small abundances. As $\lambda_{HS}$ increases to $10^{-8}$, ALP production becomes more efficient, although its abundance remains well below equilibrium. For $\lambda_{HS}=10^{-5}$, the ALP reaches a significantly larger abundance, which remains approximately constant before decaying into dark matter. Finally, for $\lambda_{HS}=10^{-2}$, the ALP closely follows its equilibrium abundance at high temperatures, suggesting that it reaches thermal equilibrium with the primordial plasma. Its subsequent depletion leads to a smaller final dark matter abundance. These results suggest that the non-monotonic dependence on $\lambda_{HS}$ may arise from the interplay between ALP production and its depletion through interactions with the thermal bath.

\begin{figure}
    \centering
    \includegraphics[width=\linewidth]{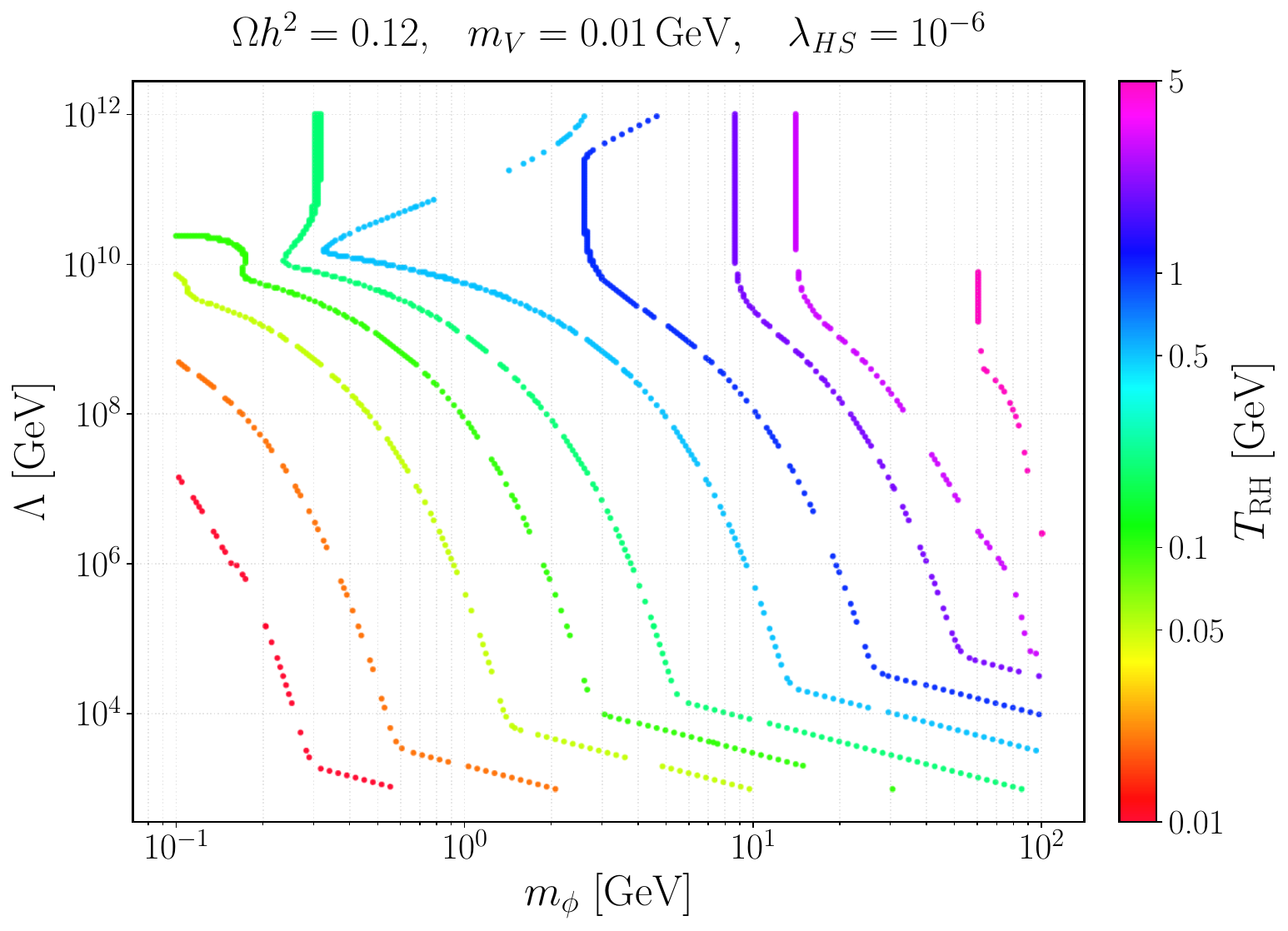}
    \caption{Parameter space compatible with the observed dark matter relic abundance in the $(m_\phi,\Lambda)$ plane. The color scale represents the reheating temperature, $T_{\mathrm{RH}}$.}
    \label{fig:saturation_lamhs}
\end{figure}

To explore the implications of these effects across the parameter space, we performed a broader scan, as shown in Figure \ref{fig:saturation_lamhs}. For low reheating temperatures, the parameter space compatible with the observed relic density closely resembles that obtained in the pure dark-axion portal scenario, indicating that the contribution of the Higgs-portal remains subdominant. However, as $T_{\mathrm{RH}}$ increases, deviations become more pronounced, particularly for larger values of $\Lambda$, where the dark-axion portal is more strongly suppressed. These results illustrate how the inclusion of the Higgs-portal modifies the cosmologically viable parameter space, opening up the possibility of exploring collider signatures in regions characterized by weaker dark-axion portal interactions.


\section{LLP phenomenology at the FCC-ee}
\label{sec:LLP}

The Future Circular Collider (FCC)~\cite{FCC:2025lpp} is a future collider proposed at CERN that aims to extend the LHC circumference to approximately 91 km. It is the recommended next-generation collider by the European Strategy for Particle Physics Update (ESPPU)~\cite{EuropeanStrategyforParticlePhysicsPreparatoryGroup:2019qin,European:2720129}. It plans to collide electrons and positrons in a first stage (FCC-ee)~\cite{Benedikt:2651299,Agapov:2022bhm}, providing a high-luminosity and clean environment for new physics searches. Three center-of-mass energy runs are designed to enable precise electroweak physics, Higgs boson and top quark measurements, detailed in Table~\ref{lumino_table}.  

\begin{table}[h!]
    \centering
    \begin{tabular}{|c|c|c|c|}
    \hline
        Stage & $Z$ pole &$ZH$ & $t\bar{t}$  \\
        \hline
         $\sqrt{s}$ [GeV]&$91.2$  & $240$ & $365$ \\ 
         Integrated luminosity [ab$^{-1}$]   &  $205$  & $10.8$    & $2.70$   \\
         \hline
    \end{tabular}
    \caption{Center-of-mass energy and integrated luminosity for the stages of the FCC-ee that we will consider for this work, as presented in Ref. \cite{benedikt-2025}.}
    \label{lumino_table}
\end{table}

The two different mass hierarchies considered in this work will give rise to different phenomenology at FCC-ee. For $m_{\phi}<m_{V}$, the DM candidate is the ALP. We first study the process $e^{+}e^{-}\rightarrow \phi V$. We focus on $V\rightarrow f^{-}f^{+} \phi$ decaying to electrically charged displaced fermions through an off-shell $Z$ boson and study the effect in sensitivity to displaced decays at different $\sqrt{s}$. For $m_{\phi}>m_{V}$, the DM candidate is the vector and we focus on Higgs-strahlung production at $\sqrt{s}= 240$ GeV, with $e^{+}e^{-}\rightarrow Z\phi\phi$, where the long-lived mediator $\phi$ further decays displaced to $\phi\rightarrow V f^{-}f^{+}$. In both scenarios, production cross-sections were generated with \texttt{MadGraph5\_aMC@NLO}~\cite{Alwall:2011uj,Alwall:2014hca} with initial state radiation (ISR) effects enabled. The generated \texttt{lhe} event files were further processed in \texttt{Pythia8}~\cite{Sjostrand:2014zea} for parton shower, hadronization, and for extracting the event kinematics of the decay of the long-lived mediator (either $V$ for the pure dark-axion or $\phi$ when opening up the Higgs-portal). We then estimate the probability of decay within the acceptance of the proposed IDEA detector at FCC-ee, targeting signatures of at least one (1DV) or exactly two displaced vertices (2DV).

\subsection{Pure dark-axion portal}

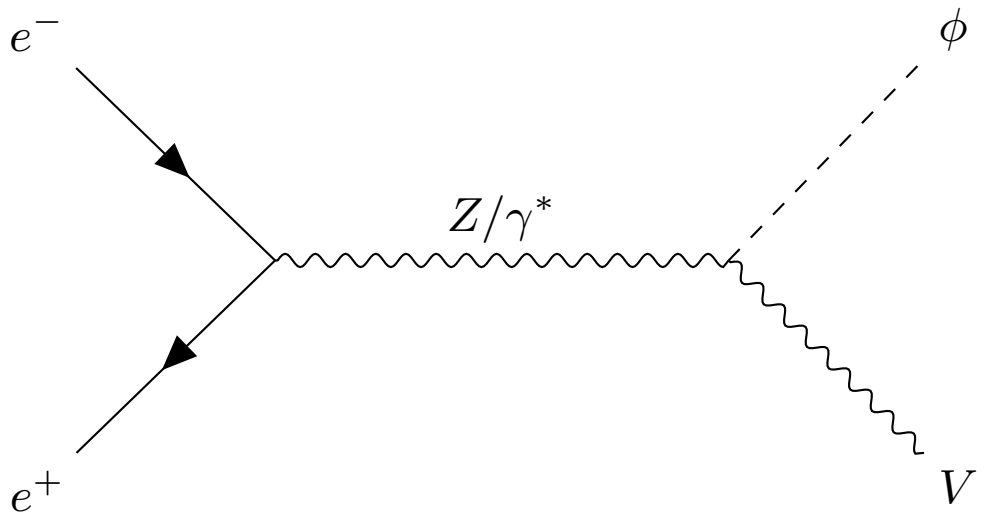
\begin{figure}[h!]
  \centering
  \begin{tikzpicture}[scale=1.0, transform shape]
  \begin{feynman}

    \vertex (a);
    \vertex [above left=1.8cm of a]  (i1) {\(e^{-}\)};
    \vertex [below left=1.8cm of a]  (i2) {\(e^{+}\)};

    \vertex [right=3cm of a]         (b);
    \vertex [above right=1.8cm of b] (f1) {\(\phi\)};
    \vertex [below right=1.8cm of b] (f2) {\(V\)};

    \diagram* {
      (i1) -- [fermion]                                     (a),
      (a)  -- [fermion]                                     (i2),
      (a)  -- [boson, edge label=\(Z / \gamma^{*}\)]        (b),
      (b)  -- [scalar]                                      (f1),
      (b)  -- [boson]                                       (f2),
    };
  \end{feynman}
  \end{tikzpicture}
  \caption{Production of dark particles for the pure dark-axion portal scenario at the FCC-ee.}
  \label{dap_production}
\end{figure}

In the pure dark-axion portal scenario (for $m_{\phi}<m_{V}$), the production of the dark particle at the FCC-ee is mediated by the photon and $Z$ boson. See the Feynman diagram in Figure~\ref{dap_production}.


Because the process can be mediated by the $Z$ boson, the cross-section will have a resonance at $\sqrt{s}\approx m_Z=91.18$ GeV. For higher center-of-mass energies, the cross-section will be smaller (leading to a reduced sensitivity). We focus on displaced decays of the dark vector to charged visible final states coming from its 3-body decay. 

The IDEA proposed detector concept at FCC-ee~\cite{IDEAStudyGroup:2025gbt} can reconstruct displaced vertices as far as its silicon wrapper. In order to quantify the response to displaced decays, we estimate the detector acceptance as the average decay probability of the LLP to decay within the fiducial volume (f. v.) of the tracker and as far as the silicon wrapper. The acceptance is given by:

\begin{equation}
    \langle P_{decay}\rangle = \frac{1}{N_{MC}}\sum_i^{N_{MC}} e^{-L_{min}^i/\lambda^i_z}\left(1 - e^{-L^i_{max}/\lambda^i_z}\right),
    \label{avg decay prob}
\end{equation}

where $N_{MC}$ is the number of simulated Monte Carlo events, which was set to 10000 for all of our calculations, $\lambda^i_z=\beta^i\gamma^i c\tau\cos\theta^i$ is the traveled distance by the $i-$th dark mediator in the beam axis, $L^i_{min}$ and $L^i_{max}$ are the minimum and maximum distances in f. v. in the beam axis given the polar angle $\theta^i$. These distances are given by \cite{Bernal:2025qkj}:

\begin{equation}
    \begin{gathered}
        L^i_{min} = \min\left(\frac{R_I}{\tan\theta^i}, L_D\right) \\
        L^i_{max} = \min\left(\frac{R_O}{\tan\theta^i}, L_D\right) - L^i_{min},
    \end{gathered}
\end{equation}

where $R_I$ and $R_O$ are the inner and outer radius of the detector, respectively, and $L_D$ is half of its total length.  Table~\ref{tab:IDEAdim} shows these detector dimensions.

\begin{table}[h!]
    \centering
    \begin{tabular}{|c|c|c|c|}
        \hline
        Section & $R_I$ [mm] & $R_O$ [mm]& $L_D$ [mm]\\
        \hline
        Vertex Detector & $13.7$ & $315$ & $930$\\
        \hline
        Silicon Wrapper & $13.7$ & $2080$ & $2400$ \\
        \hline
    \end{tabular}
    \caption{Dimensions of the IDEA vertex detector and the silicon wrapper. Values from Ref.~\cite{IDEAStudyGroup:2025gbt}.}
    \label{tab:IDEAdim}
\end{table}

\begin{figure}[h!]
    \centering
    \includegraphics[width=1.0\linewidth]{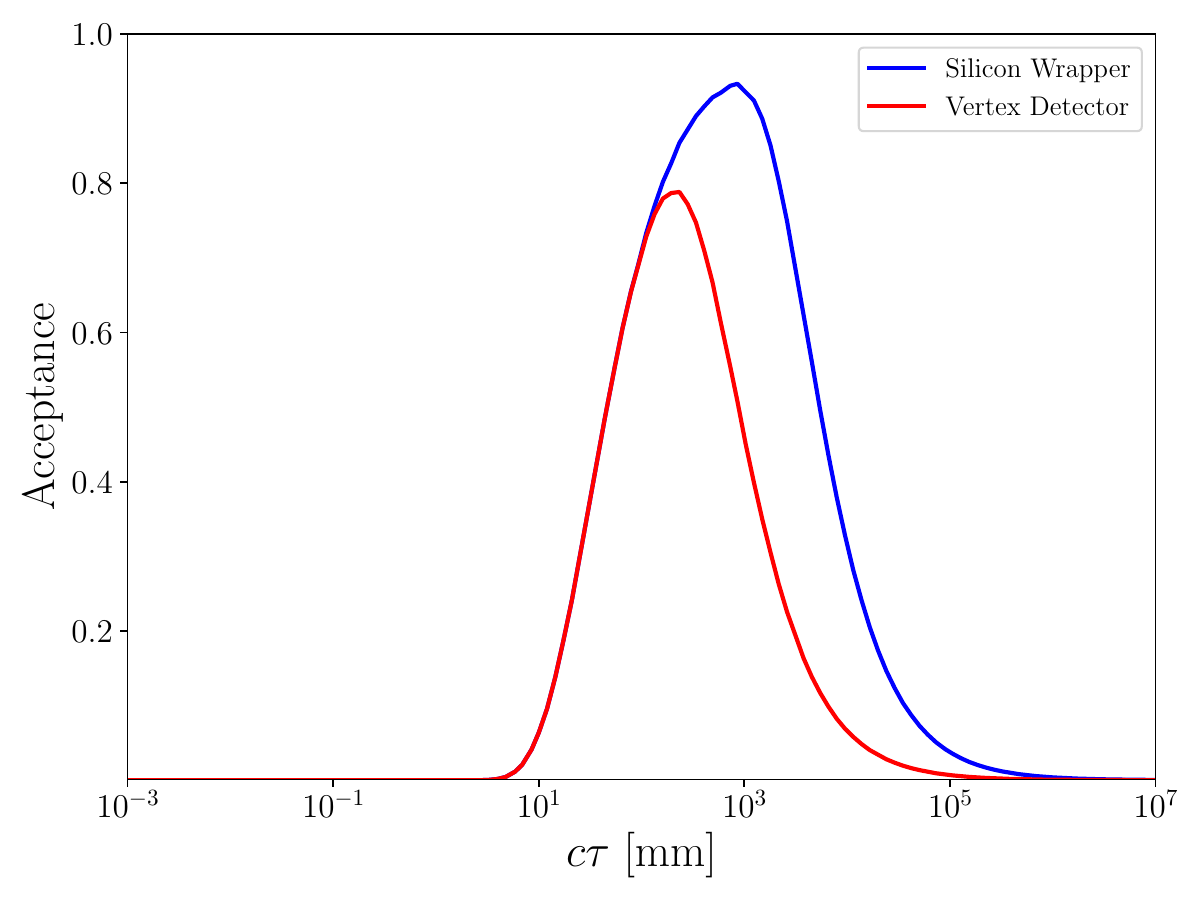}
    \caption{Average decay probability for the vertex detector and as a far as the silicon wrapper as a function of $c\tau$ in the pure dark-axion portal scenario. We used $m_\phi=0.1$ GeV, $m_V=50$ GeV.}
    \label{acceptance_ctau}
\end{figure}

In Figure \ref{acceptance_ctau} we display the average probability of decay or acceptance at both the vertex detector and silicon wrapper for a fixed choice of $m_V=0.1$ GeV, $m_\phi=50$ GeV, and $\sqrt{s}=91.2$ GeV. As a greater acceptance includes the fiducial region until the silicon wrapper, we consider the whole-box tracker box in an optimistic scenario. Therefore, our proposed strategy for the pure dark-axion portal consists of at least 1 displaced vertex (1DV) made from charged particles coming from the LLP decay within the IDEA tracker, which considers decay positions up until the silicon wrapper.

We can now estimate the number of expected events for the pure dark-axion portal scenario as

\begin{equation}
    N = \sigma \times \text{BR} _{vis}\times \langle P_{decay}\rangle \times \mathcal{L}_{int},
\end{equation}

where $\sigma$ is the production cross-section for $e^{+}e^{-} \rightarrow \phi V$, $\text{BR}_{vis}=\text{BR}   (V\rightarrow f^{+}f^{-}\phi)$ and $\mathcal{L}_{int}$ the integrated luminosity.

\begin{figure}[htbp]
    \centering

    \begin{subfigure}{\linewidth}
        \centering
        \includegraphics[width=\linewidth]{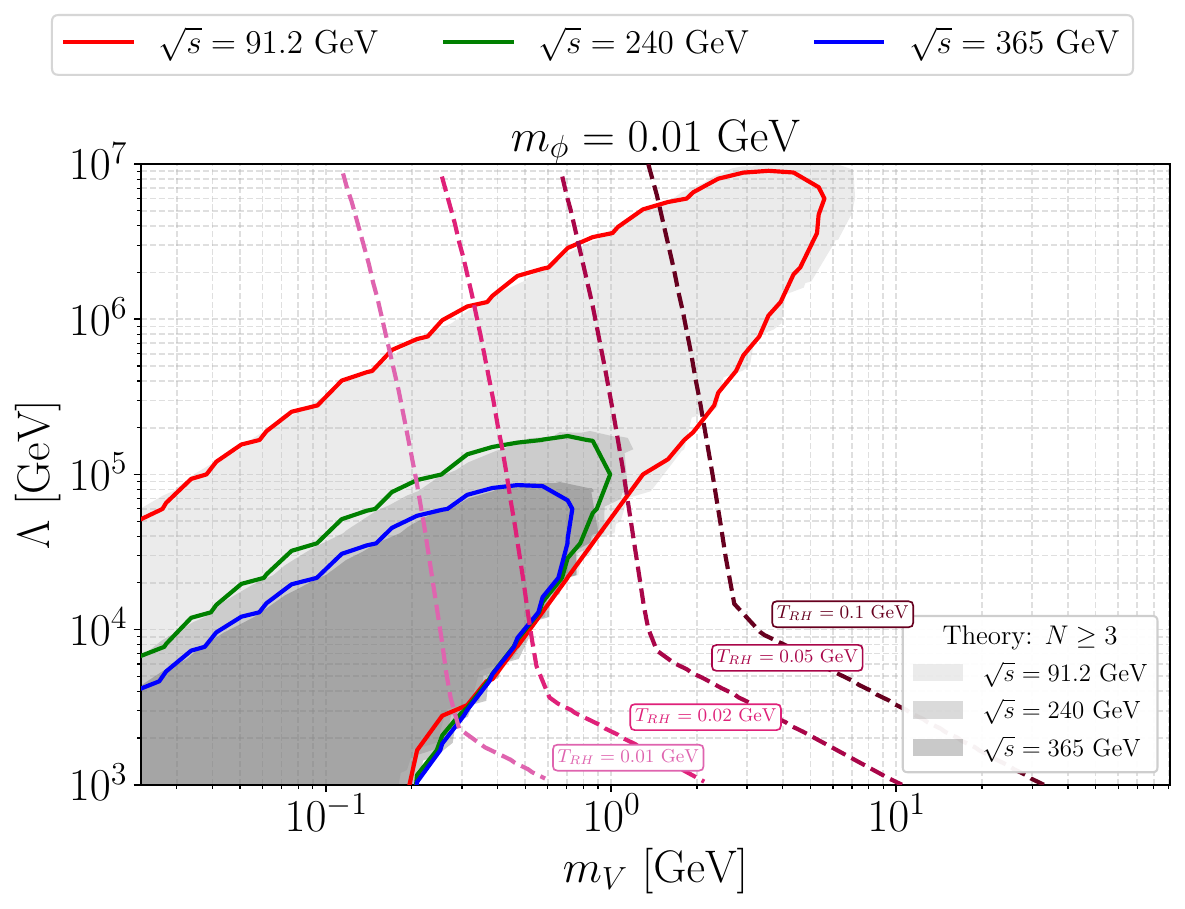}
        \phantomcaption
        \label{fig:displaced_axion_portal_001}
    \end{subfigure}

    \begin{subfigure}{\linewidth}
        \centering
        \includegraphics[width=\linewidth]{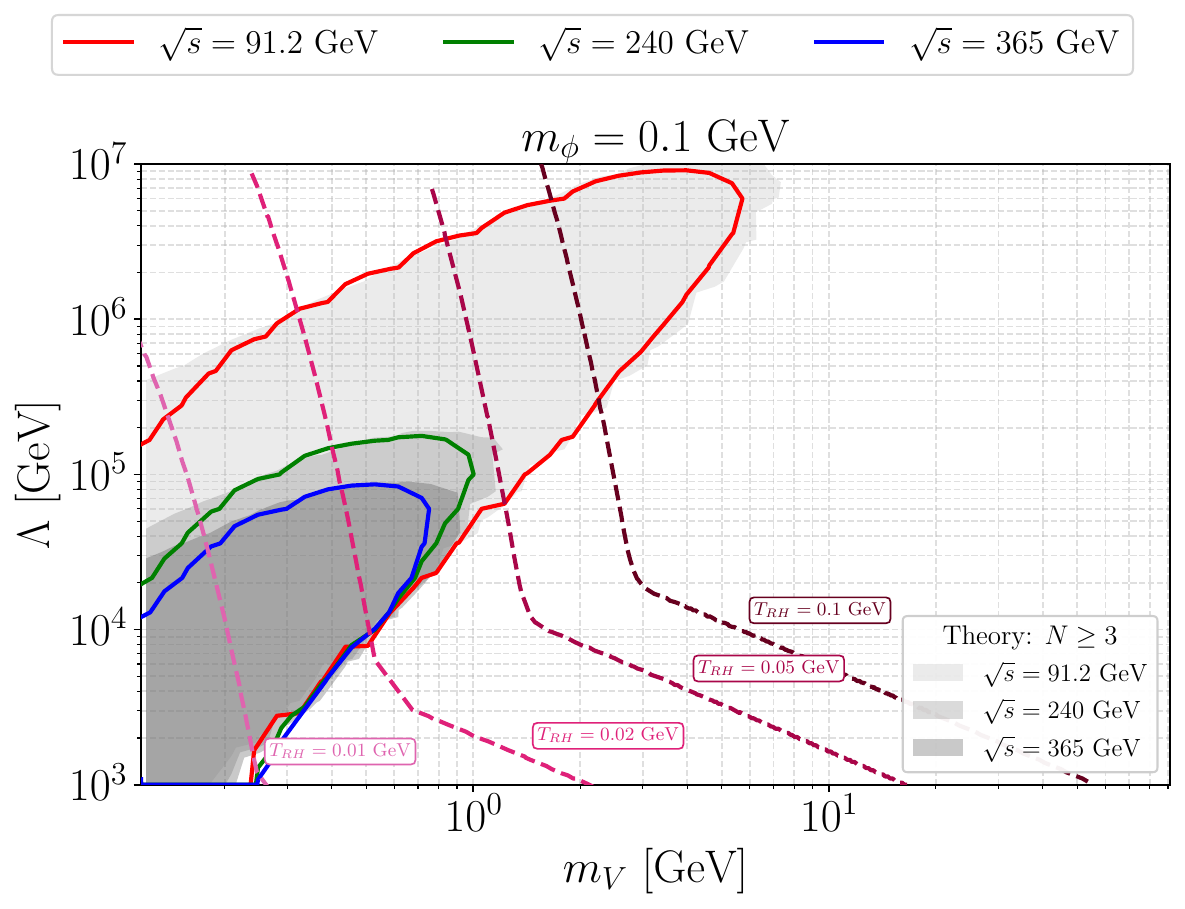}
        \phantomcaption
        \label{fig:displaced_axion_portal_01}
    \end{subfigure}

    \begin{subfigure}{\linewidth}
        \centering
        \includegraphics[width=\linewidth]{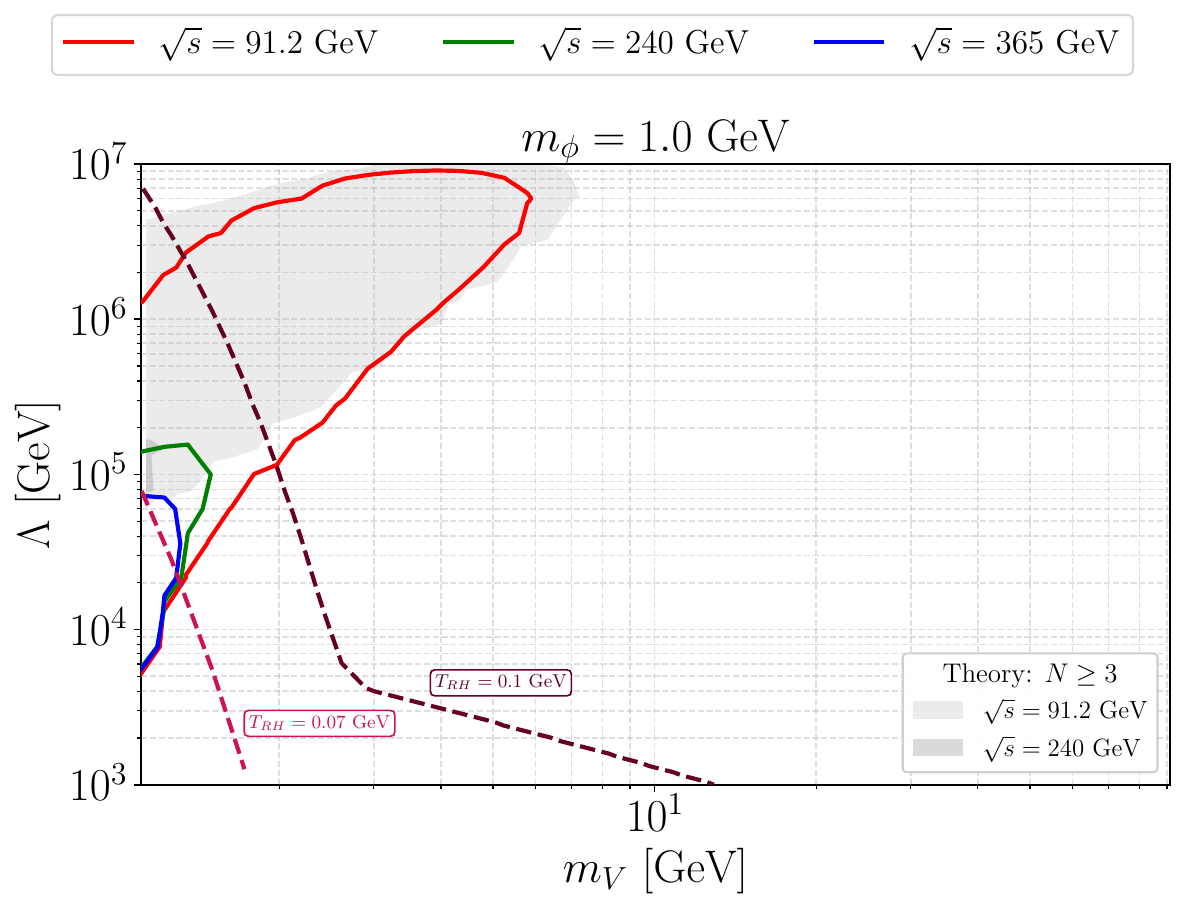}
        \phantomcaption
        \label{fig:displaced_axion_portal_10}
    \end{subfigure}

    \caption{Sensitivity of IDEA in the dark photon mass $m_{V}$ vs. $\Lambda$ plane for the pure dark-axion portal scenario with 1DV. Dashed lines show curves of the reheating temperature, $T_{\text{RH}}$, that satisfy the correct relic abundance.  Solid lines correspond to 3 signal events at different center-of-mass energies. Grey regions illustrate contours for the  massless-DM approximation. The three panels correspond to fixed representative choices for the DM mass
    (top) $m_\phi=0.01$ GeV, (middle) $m_\phi=0.1$ GeV, and
    (bottom) $m_\phi=1.0$ GeV.}
    \label{fig:displaced_axion_portal}
\end{figure}

Figure~\ref{fig:displaced_axion_portal} show contours, as a function of the vector mediator mass and scale $\Lambda$, placed at $N = 3$,  corresponding to a $95\%$ C.L. exclusion limit under the zero background approximation for our
phenomenological sensitivity estimates\footnote{A full background analysis is beyond the scope of this paper, as the exotic signature of a displaced vertex is affected by very low and mostly instrumental backgrounds. The clean environment at FCC-ee probes ideal to search for long-lived particles~\cite{Chrzaszcz:2021nuk}. The effect of non-zero background could be understood by placing a contour at higher $N$, so the exclusions would lie inside our optimistic assumption.}. Each colored contour corresponds to cross-sections calculated at the three center-of-mass energies and respective luminosities in Table~\ref{lumino_table}. The highest sensitivity is achieved at the $Z$ pole run as expected (red solid lines). The accessible parameter space reaches $\Lambda\simeq 10^{7}$ GeV in this case for $m_{V}\simeq 40$ GeV and $m_{\phi}=0.01$ GeV. This reach is slightly lower when compared to the massless-DM analytical approximation of the 3-body decay~\cite{Jodlowski:2024ayf} (with cross-section computed as in Appendix~\ref{sec.appendix}), shown in the light gray region. As the ALP DM mass grows, the reach in $\Lambda$ shrinks as the decays of $V$ start to be longer-lived for the same mass (see Eq.~\ref{eq:Vgammaphi}), falling outside the IDEA f. v. We also overlay curves at different reheating temperatures $T_{\text{RH}}$ that yield the correct relic abundance. Overlapping regions within the collider reach at FCC-ee can be placed for $T_{\text{RH}}$ as low as 0.01 GeV, which could be tested at all three center-of-mass energies for DM masses of 0.1 and 0.01 GeV. For a higher DM mass of 1 GeV (bottom panel), the overlap is smaller, again, due to lower cross-sections away from the $Z$ pole. 

\subsection{Opening up the Higgs-portal }

\begin{figure}[h!]
    \centering
    \begin{tikzpicture}[scale=1.0, transform shape]
    \begin{feynman}
        \vertex (a);
        \vertex [above left=1.8cm of a]  (i1) {\(e^{-}\)};
        \vertex [below left=1.8cm of a]  (i2) {\(e^{+}\)};
    
        \vertex [right=3cm of a]         (b);
        \vertex [above right=1.8cm of b] (f1) {\(Z\)};
        \vertex [below right=1.5cm of b] (c);
        \vertex [dot, fill=black, minimum size=5pt] at (c) {};
        \vertex [above right=1.8cm of c] (f2) {\(\phi\)};
        \vertex [below right=1.8cm of c] (f3) {\(\phi\)};
    
        \diagram* {
          (i1) -- [fermion]                                (a),
          (a)  -- [fermion]                                (i2),
          (a)  -- [boson, edge label=\(Z^{*}\)]            (b),
          (b)  -- [boson]                                  (f1),
          (b)  -- [scalar, edge label'=\(H\)]              (c),
          (c)  -- [scalar]                                 (f2),
          (c)  -- [scalar]                                 (f3),
        };
    \end{feynman}
    \end{tikzpicture}
    \caption{Higgs-strahlung production at the FCC-ee, followed by the Higgs decay $H\to\phi\phi$. The dot marks the Higgs-portal vertex. }
    \label{higgs_portal_process}
\end{figure}
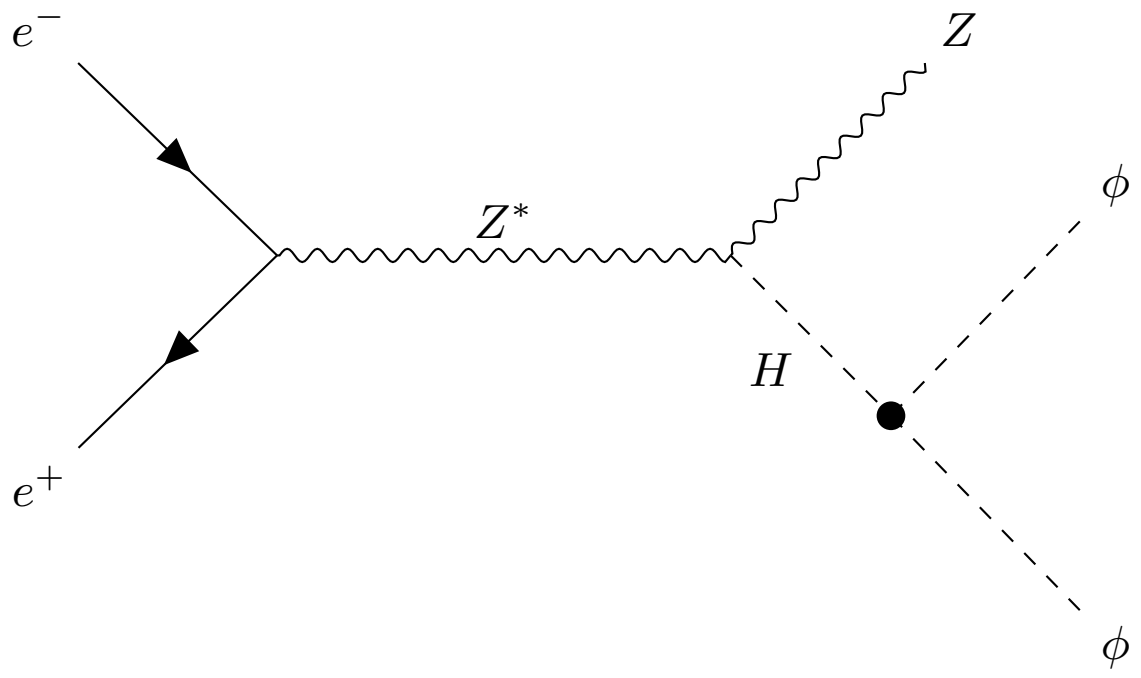

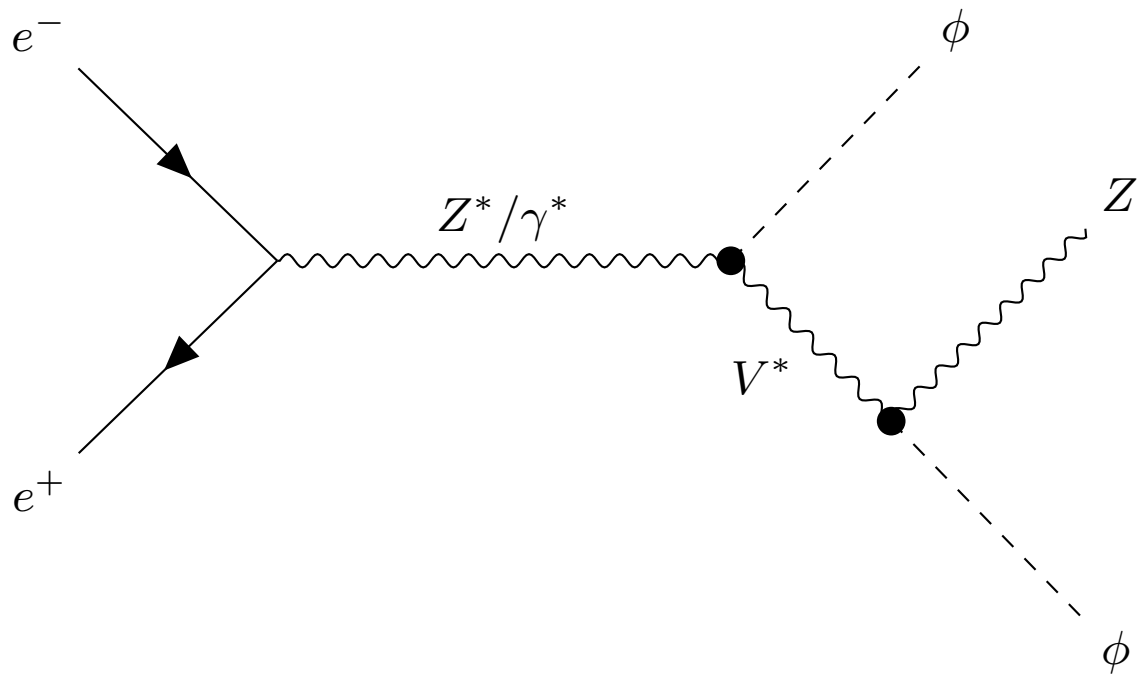
\begin{figure}[h!]
    \centering
    \begin{tikzpicture}[scale=1.0, transform shape]
    \begin{feynman}
        \vertex (a);
        \vertex [above left=1.8cm of a]  (i1) {\(e^{-}\)};
        \vertex [below left=1.8cm of a]  (i2) {\(e^{+}\)};

        \vertex [right=3cm of a]         (b);
        \vertex [dot, fill=black, minimum size=5pt] at (b) {};
        \vertex [above right=1.8cm of b] (f1) {\(\phi\)};
        \vertex [below right=1.5cm of b] (c);
        \vertex [dot, fill=black, minimum size=5pt] at (c) {};
        \vertex [above right=1.8cm of c] (f2) {\(Z\)};
        \vertex [below right=1.8cm of c] (f3) {\(\phi\)};

        \diagram* {
          (i1) -- [fermion]                                        (a),
          (a)  -- [fermion]                                        (i2),
          (a)  -- [boson, edge label=\(Z^{*}/\gamma^{*}\)]         (b),
          (b)  -- [scalar]                                         (f1),
          (b)  -- [boson, edge label'=\(V^{*}\)]                   (c),
          (c)  -- [boson]                                          (f2),
          (c)  -- [scalar]                                         (f3),
        };
    \end{feynman}
    \end{tikzpicture}
    \caption{Non-resonant processes of $e^+e^-\to Z\phi\phi$. The dot marks the axion portal coupling.}
    \label{non_resonant_portal_process}
\end{figure}

We consider the pair production of the long-lived ALP $\phi$ in the Higgs-portal scenario (for $m_{\phi} > m_{V}$) where the dark photon $V$ is now the DM candidate. An on-shell Higgs boson can be produced at $\sqrt{s}=240$ GeV at the Higgs-strahlung threshold. The process is $e^+e^-\to Z\phi\phi$ and the Feynman diagram is shown in Figure \ref{higgs_portal_process}. In our model, this diagram is not the only process that can produce $Z\phi\phi$ in the final state. Non-resonant production can also occur as in Figure \ref{non_resonant_portal_process}, where the off-shell $V$ decays to an on-shell $Z$ boson (further decaying to charged fermions) and the ALP. However, for large-enough $\lambda_{HS}$ the dominant process is the Higgs-strahlung. Meanwhile, for small-enough $\Lambda$ and $\lambda_{HS}$ the Higgs-strahlung is highly-suppressed and other channels dominate, recovering the pure dark- axion portal scenario for this final state. \\

In both cases, we have two $\phi$ that may decay to visible (electrically charged charged fermions) in the final state. For that reason, we studied two strategies depending on the number of displaced vertices (DV): at least 1DV and exactly 2DV. The at least 1 DV strategy considers that one or both $\phi$ decays inside the IDEA f. v. to visible states. The exactly 2 DV consider that both $\phi$ decay inside the f. v. to visible particles. Considering two decaying particles will slightly modify the number of expected events formula as,

\begin{equation}
    \begin{aligned}
        N_{\text{2DV}} = &\sigma \times \text{BR}_{vis}^2  \times \langle P_{decay}^1P_{decay}^2\rangle \times \mathcal{L}_{int}\\
        N_{\text{\tiny{at least 1DV}} }= &\sigma \times \left\{(\text{BR}_{vis}  \times (\langle P_{decay}^1\rangle+\langle P_{decay}^2\rangle)\right.\\&\left.-\text{BR}_{vis}^2  \times \langle P_{decay}^1 P_{decay}^2\rangle)\right\}\times \mathcal{L}_{int},
    \end{aligned}
\end{equation}

where $\sigma=\sigma(e^{+}e^{-} \rightarrow Z\phi\phi)$, $\text{BR}_{vis}=$ BR($\phi\rightarrow f^{-}f^{+} V$) and $\langle P_{decay}^j\rangle$ the average decay probability of the $j-$th $\phi$ with $j=1,2$, given for each $\phi$ LLP by Eq. \ref{avg decay prob}. \\

\begin{figure}[h!]
    \centering
    \includegraphics[width=1.0\linewidth]{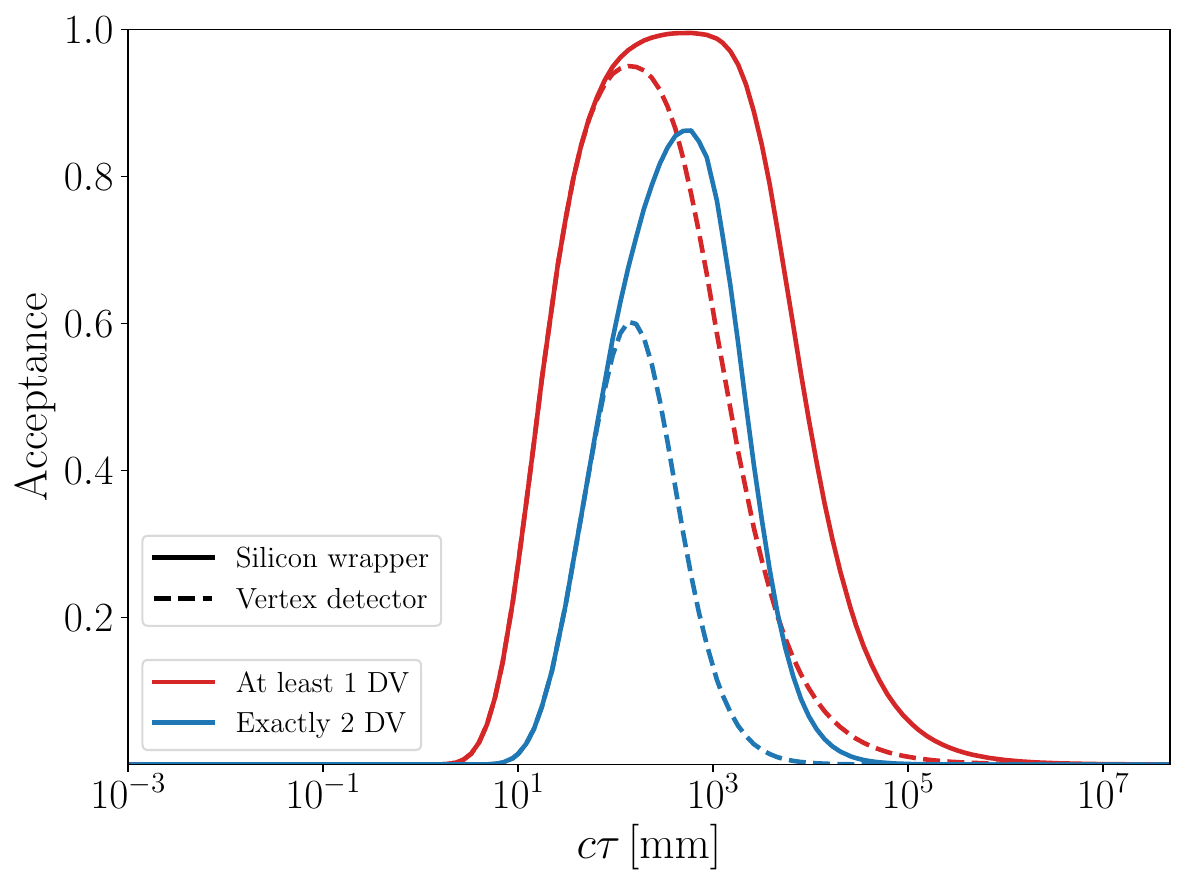}
    \caption{Average decay probability or acceptance for the at least 1DV and exactly 2DV strategies in the IDEA detector as a function of $c\tau$ in the Higgs-portal scenario. We used $m_V=0.1$ GeV, $m_\phi=50$ GeV.}
    \label{acceptance_higgs}
\end{figure}

We compared the acceptance of both strategies in Figure \ref{acceptance_higgs} using the IDEA detector, similar to Figure \ref{acceptance_ctau}. As expected, the exactly 2DV strategy is the most restrictive and confidently reduces backgrounds to negligible levels\footnote{See for instance Refs.~\cite{Ripellino:2024iem,Gallen:2026vko} for detailed experimental studies at FCC-ee for pairs of LLPs from exotic Higgs decays, and a phenomenological estimate for dark photons in~\cite{Cheung:2025kmc}.}.

\begin{figure}[h!]
    \centering
    \includegraphics[width=1.0\linewidth]{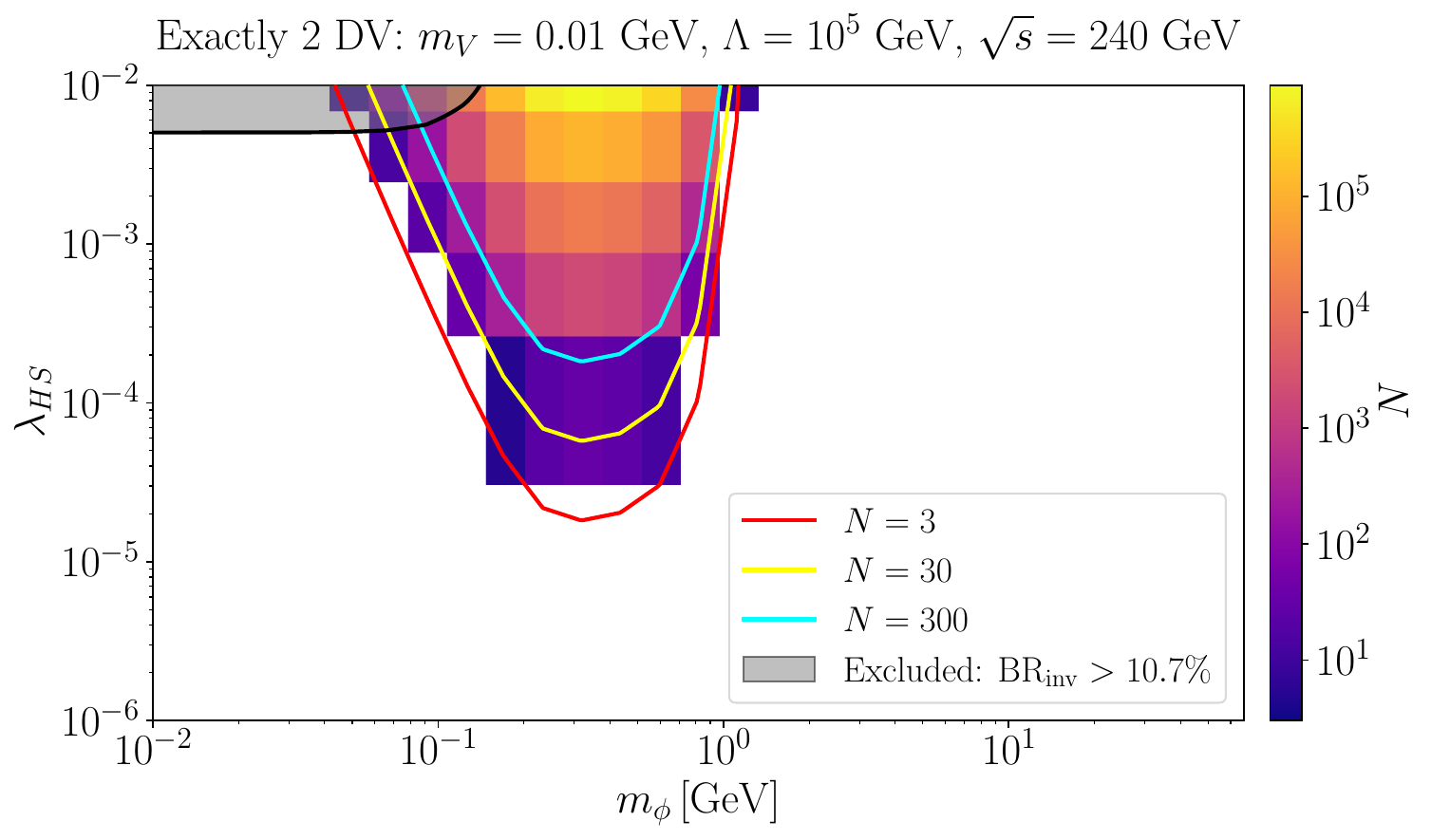}
    \caption{Sensitivity of IDEA in the ALP mass $m_{\phi}$ vs. $\lambda_{HS}$ plane for the Higgs-portal scenario with the 2DV strategy.  Solid lines correspond to $N=3$ (red), $N=30$ (yellow) and $N=300$ (cyan) signal events at $\sqrt{s}=240$ GeV.  On gray we show the excluded region using the estimated IDEA bound on invisible Higgs decays. We used $m_V=0.01$ GeV and $\Lambda=10^5$ GeV.}
    \label{lamHS_mphi_sensitivity}
\end{figure}

Figure \ref{lamHS_mphi_sensitivity} shows the number of expected events at IDEA in the ALP mass $m_{\phi}$ vs. $\lambda_{HS}$ for the 2DV strategy at $\sqrt{s}=240$ GeV. We overlay here sensitivity contours for $N=3$ (red), $N=30$ (yellow) and $N=300$ (cyan) signal events. This figure is shown for a fixed value of the new physics scale $\Lambda=10^{5}$ GeV and a fixed DM mass of 0.01 GeV. 
A different choice of $\Lambda$ will change the size of the excluded region. This is because $c\tau\sim\Lambda^2m_\phi^{-3}$, and so the parameter region that makes $c\tau$ falls inside IDEA's f. v. will move along the $m_\phi$ axis. Therefore, large values of $\Lambda$ will increase the excluded region up to $m_\phi=m_h/2$, and so the exclusion moves to the right. For smaller values of $\Lambda$, the curves move to the left. For the illustrative choices of model parameters, couplings as low as $\lambda_{HS}\sim 3\times 10^{-5}$ could be probed.

We also considered in Figure \ref{lamHS_mphi_sensitivity} the possibility of invisible Higgs decays, this is, excluding a region of the parameter space when  both $\phi$ are too long-lived, and will therefore decay outside IDEA. ATLAS has a bound of \text{BR}$(h\rightarrow \text{inv})<0.107$~\cite{ATLAS:2023tkt}. The gray region in Figure \ref{lamHS_mphi_sensitivity} therefore represents what IDEA could exclude in our model if a similar bound as the one from ATLAS were to be placed by IDEA. The conditions for this exclusion are summarized in the following expressions,

\begin{equation}
\begin{gathered}
    \text{B}_{inv}=\text{BR}(h\to\phi\phi)\times\langle P^1_{out}P^2_{out}\rangle<0.107, \\
    \langle P^1_{out}P^2_{out}\rangle=e^{-L^1_{out}/\lambda^1_z} \times e^{-L^2_{out}/\lambda^2_z}
\end{gathered}
\end{equation}

where $\langle P^1_{out}P^2_{out}\rangle$ is the average decay probability of both $\phi$ decaying outside IDEA, and $L_{out}=\text{min}(R_O/\tan\theta,L_D)$ is the outer distance of the detector given the polar angle $\theta$. We considered that both $\phi$ would decay completely outside the detector bounded with $R_O=5500$ mm and $L_D=5500$ mm. This restriction complements in model parameter space that of displaced searches.

\begin{figure}[h!]
    \includegraphics[width=1.0\linewidth]{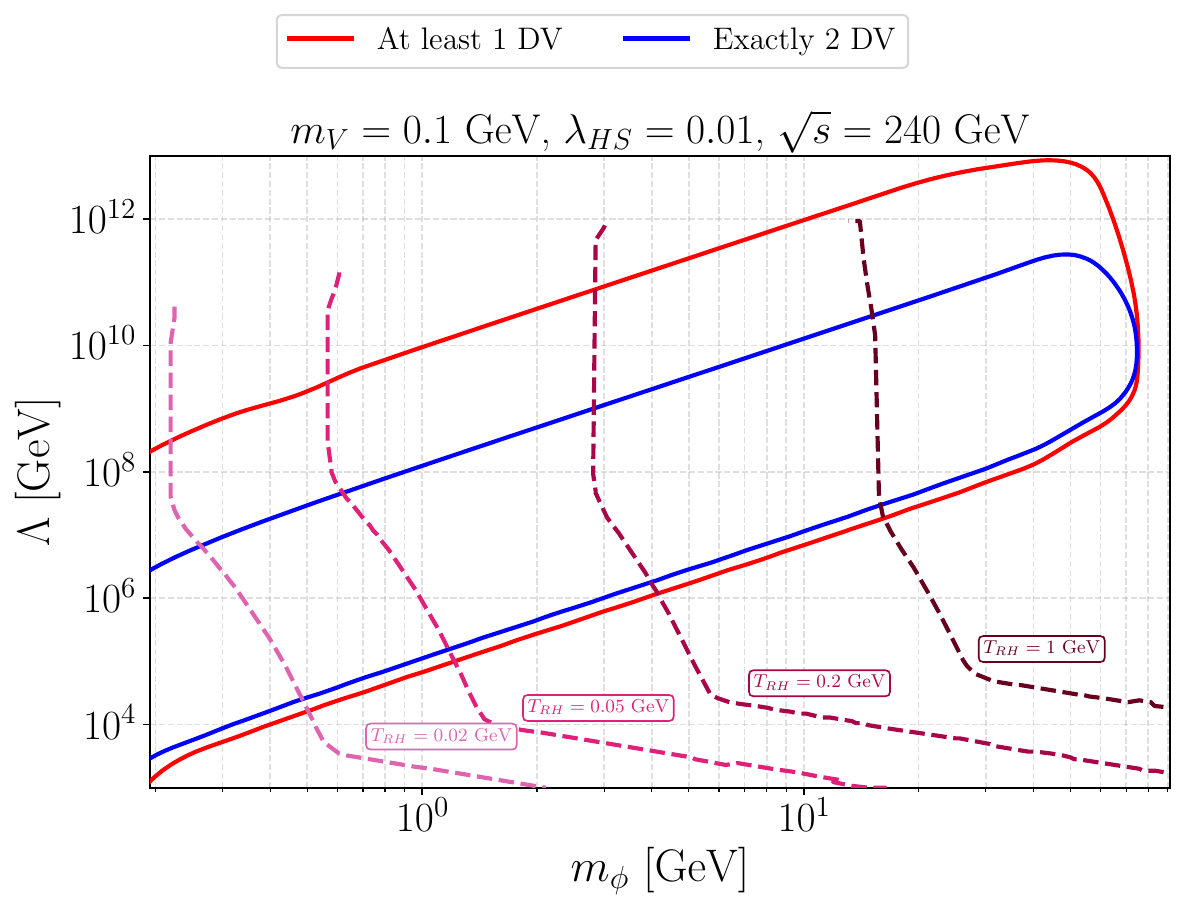}
\caption{Sensitivity of IDEA at $\sqrt{s}=240$ GeV in the ALP mass $m_{\phi}$ vs. $\Lambda$ plane for the Higgs-portal scenario
with 1DV (red) and 2DV (blue) strategies. Dashed lines show curves of the reheating
temperature, $T_{\text{RH}}$, that satisfy the correct relic
abundance.}
\label{fig:higgs_portal_limit}
\end{figure}

We finally show in Figure~\ref{fig:higgs_portal_limit}  contours at $N=3$ for both the 1DV and 2DV strategies at $\sqrt{s}=240$ GeV, as a function of ALP mediator mass and scale $\Lambda$, for a fixed choice of the DM mass of 0.1 GeV and Higgs-portal coupling $\lambda_{HS}=0.01$. We also overlay curves of the reheating
temperature, $T_{\text{RH}}$, that satisfy the correct relic
abundance. Sensitivity to $\Lambda$ as large as $\sim 10^{12}$ GeV can be achieved for an ALP mass of $m_{\phi}\approx 50$ GeV for the 1DV case. This reach goes down by about an order of magnitude in $\Lambda$ in the 2DV case. Overlapping regions of reheating between $T_{\text{RH}}=0.02$ GeV and $T_{\text{RH}}=1$ GeV could be accessed in the Higgs-portal scenario.

\section{Conclusions}
\label{sec:summary}

We explore the dark matter and collider phenomenology at FCC-ee of a model  predicting long-lived dark photons or ALPs. Depending on the mass hierarchies, either the dark photon or the ALP can be the dark matter candidate, produced via the freeze-in mechanism, which is sensitive to the initial conditions of the early Universe such as the reheating temperature $T_{\text{RH}}$. Working under the instantaneous reheating approximation, and once the pure dark-axion or Higgs-portal scenario is fixed, the long-lived mediator (the dark photon for ALP DM or the ALP in case of vector DM) can decay to DM and displaced visible final states. Such decays could be identified at FCC-ee, and within a region where the DM relic abundance can be satisfied for different reheating temperatures at the GeV scale and below.

We extend the dark phenomenology study for the so-called pure dark-axion portal with respect to previous work by solving for the coupled Boltzman equations numerically without imposing the pure freeze-in approximation, and departing from the massless ALP DM approximation when considering 3-body displaced decays. We also study different runs of FCC-ee and estimate, under the justified zero-background assumption, the probability of decay of the long-lived dark photon within the fiducial region of the proposed IDEA detector. Values of the new physics scale $\Lambda$ as large as $10^{7}$ GeV for FCC-ee running at the $Z$ pole could be probed for dark photons in the GeV scale, while DM remains in the sub-GeV scale.

We also consider a new signal by opening up the Higgs-portal at FCC-ee for the case of vector DM, where the long-lived ALP mediator can be pair produced dominantly via Higgs-strahlung, when the Higgs-portal coupling is large enough. We study the probability of decay at the Higgs run, and estimate the sensitivity when at least 1 or exactly the 2 ALPs decay inside the fiducial volume of IDEA, yielding signatures with either 1 or 2 displaced vertices. Larger values of $\Lambda$ can be accessed in the Higgs-portal case, reaching $10^{12}$ GeV for GeV scale ALPs, while the DM relic abundance can be satisfied for overlapping regions in $T_{\text{RH}}$ that can grow to 1 GeV. Higgs-portal couplings as low as $\sim 3\times 10^{-5}$ could be probed in our settings with displaced searches.

A more realistic detector simulation, taking into account also reconstruction efficiencies, would reduce our signal event numbers. Nevertheless, our phenomenological study demonstrates that FCC-ee could access regions of parameter space that are well motivated by freeze-in dark matter, and highlights the complementarity of parameter space accessible in the pure dark-axion portal and the Higgs-portal scenarios with displaced signals. This therefore  motivates 
a fully fledged experimental study that can further strengthen the link between long-lived particles and freeze-in dark matter with low scale reheating.

\begin{acknowledgments}
We thank Vicente Strauch for pointing out the \texttt{darkOmegaNTR} routine and Bastián Díaz for useful comments. PA acknowledges support from ANID BECAS/DOCTORADO NACIONAL 21250555. GC acknowledges support from ANID FONDECYT grant No. 1250135. We also acknowledge support from ANID – Millennium Science Initiative Program ICN2019\_044.
\end{acknowledgments}

\appendix
\label{sec.appendix}
\section{Cross-section in the pure dark axion portal}

In order to compare with the analytical estimates in Ref.~\cite{Jodlowski:2024ayf}, we derive the expression for the production cross-section of $e^+e^-\to \phi V$ in the $m_\phi<m_V$ mass hierarchy. There are two meditator of the process $e^+(k_1)e^-(k_2)\to \phi(p_\phi) V(p_V)$, a photon contribution and the $Z$ boson contribution given by,



\begin{equation}
    i\mathcal{M}_\gamma=i\frac{c_We}{s\Lambda}\epsilon^{\mu\nu\alpha\beta}p_{V\mu}q_\alpha\epsilon_{V\beta}^*[\bar{v}(k_2)\gamma_\nu u(k_1)],
\end{equation}
\begin{equation}
\begin{aligned}
    i\mathcal{M}_Z=&-i\frac{s_Wg_W}{2c_W\Lambda(s-m_Z^2+im_Z\Gamma_Z)}\\ &\times \epsilon^{\mu\nu\alpha\beta}p_{V\mu}q_\alpha\epsilon_{V\beta}^*[\bar{v}(k_2)\gamma_\nu(c_V^e-c_A^e\gamma^5) u(k_1)],
\end{aligned}
\end{equation}

where $e$ is the electric charge of the electron, $g_W$ the $SU(2)_L$ gauge coupling, $\Gamma_Z=2.4955\pm0.0023$ \cite{ParticleDataGroup:2020ssz}, $q=k_1+k_2$, and $\epsilon_V$ is the polarization vector of $V$. Considering the following expression for the cross-section,
\begin{equation}
    \frac{d\sigma}{dt}=\frac{1}{16\lambda(s,m_e^2,m_e^2)}\langle|\mathcal{M}|^2\rangle,
\end{equation}

where $\lambda(a,b,c)=a^2+b^2+c^2-2ab-2ac-2bc$ is the Källén function, and $t=(k_1-p_\phi)^2=(k_2-p_V)^2$ is the Mandelstam variable. After integrating, we have

\begin{equation}
\begin{aligned}
\sigma_{\rm tot}=&\frac{1}{4}\sqrt{s\frac{\lambda_f}{\lambda_i}}\Bigg\{
\frac{\alpha_\text{EM}c_W^2}{\Lambda^2}\frac{\lambda_f(2m_e^2+s)}{6s^{7/2}}\\
&+\frac{g_W^2}{4c_W^2}\frac{s_W^2}{\Lambda^2}\,
\frac{1}{24\pi s^{3/2}\big[(s-m_Z^2)^2+m_Z^2\Gamma_Z^2\big]}\\
&\qquad\times\Big[6m_e^2c_-\big(\lambda_f+2sm_{\gamma'}^2\big)\\
&\qquad\qquad+c_+\Big(\frac{\lambda_f\lambda_i}{s}-12sm_e^2m_{\gamma'}^2\Big)\Big]\\
&-\frac{g_W}{2c_W}\frac{c_W s_W}{\Lambda^2}\,
\frac{ec_V^e(s-m_Z^2)}{12\pi s^{5/2}\big[(s-m_Z^2)^2+m_Z^2\Gamma_Z^2\big]}\\
&\qquad\times\Big[\lambda_f(s+m_e^2)-2sm_e^2\big(s+4m_{\gamma'}^2-2m_\phi^2\big)\Big]
\Bigg\},
\end{aligned}
\end{equation}
where $\lambda_f=\lambda(s,m_\phi^2,m_V^2)$ and $\lambda_i=\lambda(s,m_e^2,m_e^2)$, $c_\pm=(c_V^e)^2\pm(c_A^e)^2$, and $\alpha_\text{EM}=e^2/4\pi$. By neglecting the mass of the electron, considering $g_W=e/s_W$, $c_V^e=-1/2+2s_W^2$ and $c_A^e=-1/2$, and defining $g_{a\gamma\gamma'}=c_W/\Lambda$ and $g_{aZ\gamma'}=-s_W/\Lambda$, we recover the expression in Ref. \cite{Jodlowski:2024ayf}.

\bibliography{references}
\bibliographystyle{apsrev4-1}
\end{document}